\pdfoutput=1
\documentclass[aps,prd,twocolumn,superscriptaddress,preprintnumbers,showkeys,nofootinbib,longbibliography,floatfix,amsmath,amssymb,amsfonts]{revtex4-2}
\usepackage{graphicx}
\DeclareUnicodeCharacter{03C0}{\ensuremath{\pi}}
\DeclareUnicodeCharacter{03C3}{\ensuremath{\sigma}}
\usepackage{bm}
\usepackage{array}
\usepackage{multirow}
\usepackage{amsmath}
\usepackage{amssymb}
\usepackage{amsfonts}
\usepackage{float}
\usepackage{dsfont}
\usepackage{slashed}
\usepackage{booktabs}
\usepackage{makecell}
\usepackage{braket}
\usepackage[sort&compress]{natbib}
\usepackage[normalem]{ulem}
\usepackage{empheq}
\usepackage{color}
\usepackage[svgnames,x11names,table]{xcolor}
\usepackage[colorlinks=true,linkcolor=MediumBlue,citecolor=MediumBlue,urlcolor=MediumBlue]{hyperref}
\usepackage{appendix}

\graphicspath{{figures/ana/}{figures/}{./}}
\newcommand{\MSbar}{\overline{\mathrm{MS}}}

\newcommand{\tins}{t_{\rm ins}}
\newcommand{\tcut}{t_{\rm ins}^{\rm cut}}
\newcommand{\tslow}{t_s^{\rm low}}
\newcommand{\tsmax}{t_s^{\rm max}}
\newcommand{\dEtwo}{\Delta E_{\rm 2pt}}
\newcommand{\dEthree}{\Delta E_{\rm 3pt}}
\newcommand{\dEtwoj}{\Delta E_{\textrm{2pt}, j}}
\newcommand{\dEthreej}{\Delta E_{\textrm{3pt}, j}}
\newcommand{\gS}[1]{g_S^{#1}}

\begin{document}

\title{Nucleon scalar charges from lattice QCD at the physical point in the continuum limit}

\author{C.~Alexandrou} \affiliation{Department of Physics, University of Cyprus, P.O. Box 20537, 1678 Nicosia, Cyprus}\affiliation{Computation-based Science and Technology Research Center, The Cyprus Institute, 20 Kavafi Str., Nicosia 2121, Cyprus}
\author{C.~Iona}
\affiliation{Department of Physics, University of Cyprus, P.O. Box 20537, 1678 Nicosia, Cyprus}
\author{G.~Koutsou}
\affiliation{Computation-based Science and Technology Research Center, The Cyprus Institute, 20 Kavafi Str., Nicosia 2121, Cyprus}
\author{Y.~Li}
\affiliation{Department of Physics, University of Cyprus, P.O. Box 20537, 1678 Nicosia, Cyprus}
\author{S.~Paul}
\email[Corresponding author: ]{paul.srijit@ucy.ac.cy}
\affiliation{Department of Physics, University of Cyprus, P.O. Box 20537, 1678 Nicosia, Cyprus}
\author{G.~Spanoudes}
\affiliation{Department of Physics, University of Cyprus, P.O. Box 20537, 1678 Nicosia, Cyprus}

\begin{abstract}
\vspace{2pt}
\centerline{\includegraphics[width=0.13\textwidth]{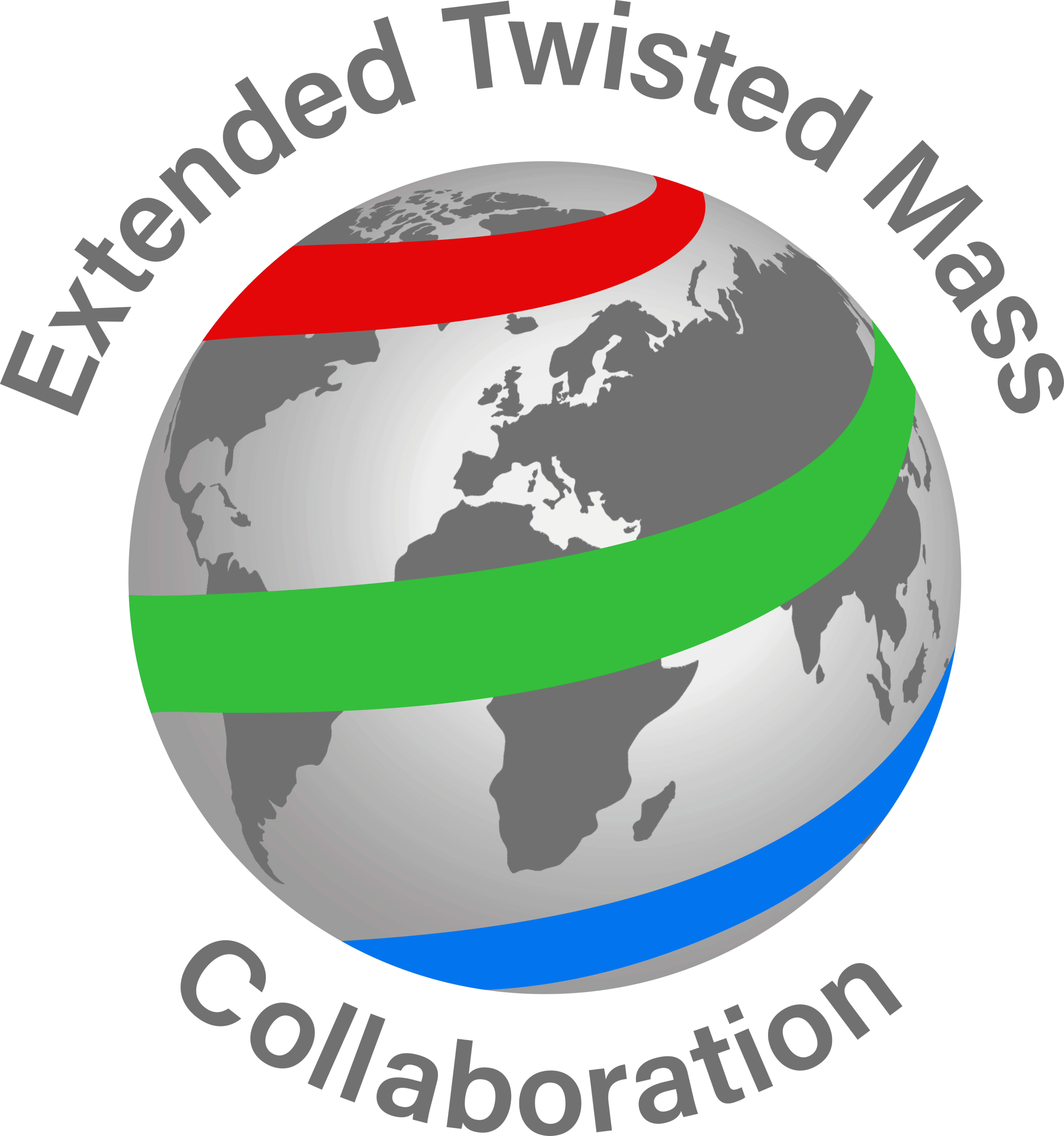}}
\vspace{10pt}
We present the scalar charges of the nucleon in lattice QCD with $N_f=2+1+1$ twisted-mass clover-improved fermions at the physical pion mass. We use four ensembles with lattice spacings between $0.080$ and $0.049$~fm and spatial extents of $5.1$--$5.5$~fm to obtain the isovector, isoscalar light, strange and charm scalar charges, $\gS{u-d}$, $\gS{u+d}$, $\gS{s}$ and $\gS{c}$, respectively, evaluating both connected and disconnected contributions to the nucleon three-point functions. The excited state analysis and continuum limit is taken in one global fit of all four gauge ensembles. The scalar currents are renormalized nonperturbatively in the RI$'$-MOM scheme and converted to $\MSbar$ at $2$~GeV. We obtain $\gS{u-d}=1.04(20)(3)$, $\gS{u+d}=14.8(2.1)(0.7)$, $\gS{s}=0.59(17)(3)$ and $\gS{c}=0.057(75)(21)$, where the first error is statistical and the second systematic. We also extract  the strangeness content $y\equiv 2\gS{s}/\gS{u+d}=0.080(24)$ and the strong contribution to the neutron--proton mass difference, $(m_n-m_p)_{\rm QCD}=2.7(5)$~MeV. %
\end{abstract}


\maketitle

\section{Introduction}
\label{sec:intro}

The scalar charges of the nucleon $g_S$ determine the variation of the nucleon mass with respect to the individual quark masses. 
In the light-quark sector, the isoscalar and isovector scalar charges, $\gS{u+d}$ and
$\gS{u-d}$, determine the leading dependence of the nucleon mass on the average light-quark
mass and of the neutron--proton mass splitting on the light-quark mass difference,
respectively. By the Feynman--Hellmann theorem,
$\gS{u+d}=\partial m_N/\partial\bar m_\ell$ with $\bar m_\ell=(m_u+m_d)/2$, so that the
pion--nucleon sigma term is $\sigma_{\pi N}=\bar m_\ell\,\gS{u+d}$, while
$\gS{u-d}=\partial(m_n-m_p)/\partial(m_d-m_u)$. Both charges remain nonzero in
isospin-symmetric QCD ($m_u=m_d$, without electromagnetism), where the neutron--proton mass
splitting vanishes but its derivative with respect to the light-quark mass difference does
not. The isovector charge therefore determines the strong contribution to the splitting,
$(m_n-m_p)_{\rm QCD}=(m_d-m_u)\,\gS{u-d}$, at leading order in isospin breaking.
Isospin symmetry also relates the proton matrix element
$\braket{p|\bar uu-\bar dd|p}$ to the neutron-to-proton transition matrix element
$\braket{p|\bar ud|n}$. The latter gives the hadronic contribution to a possible nonstandard
scalar interaction in neutron and nuclear $\beta$ decay, which would appear, for example, in
the Fierz interference term. At the nucleon level its strength is proportional to
$\epsilon_S\,\gS{u-d}$, where $\epsilon_S$ is the corresponding quark-level Wilson
coefficient~\cite{Bhattacharya:2011qm,Gonzalez-Alonso:2018omy}, so that a lattice
determination of $\gS{u-d}$ is needed to translate $\beta$-decay measurements into
constraints on $\epsilon_S$.
Multiplying the flavor-diagonal scalar charges by the corresponding quark masses defines the sigma terms, $\sigma_q=m_q\gS{q}$, which quantify the explicit quark-mass contribution to the nucleon mass and, through the trace of the QCD energy--momentum tensor, constrain the remaining trace-anomaly contribution~\cite{Shifman:1978zn,Ji:1994av}. Unlike the sigma terms, which are renormalization-group invariant, the scalar charges depend on the renormalization scheme and scale.

Lattice QCD provides the nonperturbative framework to compute the scalar charges from first principles. They are defined as the nucleon matrix elements of the scalar operator, $\gS{q}=\braket{N|\bar qq|N}$ for $q=u,d,s,c$, in the forward limit. Their  evaluation requires the computation of quark-disconnected contributions in addition to the connected ones, and proper renormalization. In the twisted mass formulation, the renormalization is multiplicative requiring the computation of the pseudoscalar renormalization constants.  The isovector and isoscalar charges have been computed by several lattice groups and averaged by FLAG~\cite{FlavourLatticeAveragingGroupFLAG:2024oxs}. For the isovector charge the different methods largely agree. The isoscalar charges, usually quoted as sigma terms, are less settled: the lattice values of the light sigma term disagree among themselves and with the determination from pion--nucleon scattering, leading to a value of  $\sigma_{\pi N}=56.0(3.5)$~MeV in isospin-symmetric QCD~\cite{Hoferichter:2015dsa,Hoferichter:2023ptl}. In comparison, the  $N_f=2+1$ FLAG average value is $3.3\,\sigma$ less~\cite{FlavourLatticeAveragingGroupFLAG:2024oxs}. Pionic atoms provide an independent determination: a global fit to their level shifts and widths yields $\sigma_{\pi N}=54(7)$~MeV in isospin-symmetric QCD~\cite{Friedman:2019zhc,Hoferichter:2023ptl} in agreement with the pion--nucleon scattering analysis. 
In lattice QCD determinations, the main difficulty is the contamination of the nucleon three-point functions by multiparticle excited states. The isoscalar current couples strongly to the $N\sigma$ and $N\pi\pi$ states~\cite{Barca:2024hrl, Alexandrou:2024tin}, which at the physical pion mass the lowest state is at  $2m_\pi\approx280$~MeV above the nucleon. These contributions are suppressed in the nucleon two-point function, so the analyses that constrain the excited-state energies from the two-point function tend to underestimate the isoscalar matrix element~\cite{Gupta:2021ahb,Gupta:2023cvo,Alexandrou:2024tin,Barca:2025det,Barca:2026juc}. Refs.~\cite{Gupta:2021ahb} and ~\cite{Park:2025rxi}, using a chiral perturbation approach, identified $N\pi$ and $N\pi\pi$ excited states  as leading contributions and included them in their analysis of the nucleon three-point functions using priors for these levels. When including  these states in the fit, their value of $\sigma_{\pi N}$ increases from $42(6)$ to $61(6)$~MeV. They also computed the scalar charges using a similar analysis.

In this work, we determine $\gS{u-d}$, $\gS{u+d}$, $\gS{s}$ and $\gS{c}$ using $N_f=2+1+1$ gauge ensembles of clover-improved twisted-mass fermions generated by the Extended Twisted Mass Collaboration (ETMC) at the physical pion mass and at four lattice spacings between $0.080$ and $0.049$~fm, so that the continuum limit can be taken without requiring a chiral extrapolation. Unlike in Ref.~\cite{Alexandrou:2024ozj}, the energy gap between the first excited state and the ground state energy, $\dEthree$, is determined from the three-point function. In addition, unlike Refs.~\cite{Gupta:2021ahb} and ~\cite{Park:2025rxi}, the energy gap $\dEthree$ is determined without using priors. The continuum values follow from a global fit to all four ensembles, in which the charge and $\dEthree$ include $a^2$-terms. The consistency of the analysis is  checked by fitting each ensemble separately and extrapolating afterwards. The companion Letter~\cite{Alexandrou:2026sigma} presents the corresponding sigma terms. Here we give a detailed account of the analysis and the extraction of the scalar  charges appropriately renormalised.

The paper is organized as follows: Sec.~\ref{sec:lattice} describes the gauge ensembles used for the analysis and the statistics, Sec.~\ref{sec:corr} the correlation functions and the appropriate ratios, and Sec.~\ref{sec:excited} the analysis of the correlators, where the nucleon spectrum, the fit function and the fitting procedure are described. Sec.~\ref{sec:analysis} presents the two continuum extrapolations and the tests of the analysis, Sec.~\ref{sec:renormalization} the renormalization, Sec.~\ref{sec:tests} the stability analysis, Sec.~\ref{sec:syst} the systematic uncertainties, Sec.~\ref{sec:results} the results and Sec.~\ref{sec:comparison} the comparison with other determinations. We conclude in Sec.~\ref{sec:conclusions}. The appendices describe the one-end trick, the error propagation and minimization of the global fits, the fit windows of the continuum and excited state analysis, done either for each ensemble separately or in a single step, as well as the model average procedure based on the Akaike information criterion. 

\section{Lattice setup}
\label{sec:lattice}

We use four gauge ensembles of Wilson clover-improved twisted-mass fermions with a mass-degenerate up and down doublet and a non-degenerate strange--charm doublet ($N_f=2+1+1$), with all quark masses tuned to their physical values generated by ETMC~\cite{Alexandrou:2018egz,ExtendedTwistedMass:2022jpw,ExtendedTwistedMass:2024nyi}. At maximal twist, physical observables are automatically ${\cal O}(a)$ improved~\cite{Frezzotti:2000nk,Frezzotti:2003ni}, so that cutoff effects start at ${\cal O}(a^2)$. The parameters of the ensembles are collected in Table~\ref{tab:ensemble}. The lattice spacings and the bare quark masses are the latest ETMC determinations~\cite{ExtendedTwistedMass:2026hvp} at the isospin-symmetric point defined by $m_\pi=135.0$~MeV, $m_K=494.6$~MeV, $m_{D_s}=1967$~MeV and $F_\pi=130.5$~MeV. For the strange and charm quarks we use Osterwalder--Seiler valence quarks~\cite{Osterwalder:1977pc}, with their bare masses tuned from the meson sector~\cite{ExtendedTwistedMass:2024nyi,ExtendedTwistedMass:2026hvp}. The spatial extent of the four ensembles are in the range $L\simeq5.1$--$5.5$~fm, giving $m_\pi L\simeq3.6$--$3.9$.

\begin{table}[!htp]
\caption{Parameters of the ensembles cB211.072.64 (B64), cC211.060.80 (C80), cD211.054.96 (D96) and cE211.044.112 (E112): the lattice volume, the lattice spacing $a$~\cite{ExtendedTwistedMass:2026hvp}, the spatial extent $L$, and the nucleon mass from the two-state fit of the effective mass of each ensemble.}
\label{tab:ensemble}
\small\setlength{\tabcolsep}{3pt}
\begin{ruledtabular}
\begin{tabular}{lcccc}
Ensemble & $(L/a)^3\times T/a$ & $a$ [fm] & $L$ [fm] & $m_N$ [MeV] \\
\hline
B64  & $64^3\times128$  & 0.0797 & 5.10 & 940(5) \\
C80  & $80^3\times160$  & 0.0680 & 5.44 & 945(3) \\
D96  & $96^3\times192$  & 0.0569 & 5.46 & 945(4) \\
E112 & $112^3\times224$ & 0.0488 & 5.47 & 943(4) \\
\end{tabular}
\end{ruledtabular}
\end{table}

Tables~\ref{tbl:Stats} and~\ref{tbl:Stats-disc} list the statistics of the connected and the disconnected contributions. The connected three-point functions are computed for source--sink time separations $t_s$ ranging from $0.4$ to $1.6$~fm with the number of source positions per configuration ($n_{\rm src}$) that grows with $t_s$, from one at the smallest to ${\cal O}(100)$ at the largest, so that the statistical error is roughly uniform across values of  $t_s$. The disconnected quark loops are estimated stochastically with the one-end trick~\cite{McNeile:2006bz,Michael:2007vn} and are correlated with the two-point functions with $n_{\rm src}$ as indicated in the last row of Table~\ref{tbl:Stats}.

\begin{table*}[!htp]
\caption{Statistics used for the connected two- and three-point functions. In the first row we give the name of the
  ensemble and in the second the number of configurations analyzed per ensemble. For each ensemble, we provide the
  sink-source time separations in lattice units (first column) and physical units (second column) and the number of
  source positions per configuration (third column). The last row indicates the number of source positions used for
  the two-point functions.}
\label{tbl:Stats}
\begin{ruledtabular}
\renewcommand{\arraystretch}{1.0} 
\begin{tabular}{c ccc ccc ccc ccc}
    & \multicolumn{3}{c}{{cB211.072.64 (B64)}} 
    & \multicolumn{3}{c}{{cC211.060.80 (C80)}} 
    & \multicolumn{3}{c}{{cD211.054.96 (D96)}}
    & \multicolumn{3}{c}{{cE211.044.112 (E112)}} \\ 
    & \multicolumn{3}{c}{749 configurations} 
    & \multicolumn{3}{c}{400 configurations} 
    & \multicolumn{3}{c}{493 configurations}
    & \multicolumn{3}{c}{467 configurations} \\ 
    \cmidrule(lr){2-4} \cmidrule(lr){5-7} \cmidrule(lr){8-10} \cmidrule(lr){11-13} 
    & $t_s/a$ & $t_s$ [fm] & $n_{\rm src}$  
    & $t_s/a$ & $t_s$ [fm] & $n_{\rm src}$  
    & $t_s/a$ & $t_s$ [fm] & $n_{\rm src}$
    & $t_s/a$ & $t_s$ [fm] & $n_{\rm src}$  \\ 
    \hline
    & 8  & 0.64 & 1   & 6  & 0.41 & 1   & 8  & 0.46 & 1  & 8  & 0.39 & 1   \\
    & 10 & 0.80 & 2   & 8  & 0.54 & 2   & 10 & 0.57 & 2  & 11 & 0.54 & 2   \\
    & 12 & 0.96 & 5   & 10 & 0.68 & 4   & 12 & 0.68 & 4  & 14 & 0.68 & 4   \\
    & 14 & 1.12 & 10  & 12 & 0.82 & 10  & 14 & 0.80 & 8  & 17 & 0.83 & 8   \\
    & 16 & 1.28 & 32  & 14 & 0.95 & 22  & 16 & 0.91 & 16 & 20 & 0.98 & 16  \\
    & 18 & 1.43 & 112 & 16 & 1.09 & 48  & 18 & 1.02 & 32 & 23 & 1.12 & 32  \\
    & 20 & 1.59 & 128 & 18 & 1.22 & 45  & 20 & 1.14 & 64 & 26 & 1.27 & 64  \\
    &    &      &     & 20 & 1.36 & 116 & 22 & 1.25 & 16 & 29 & 1.42 & 128 \\
    &    &      &     & 22 & 1.50 & 246 & 24 & 1.37 & 32 &    &      &     \\
    &    &      &     &    &      &     & 26 & 1.48 & 64 &    &      &     \\
    \hline
    & \multicolumn{3}{c}{Nucleon 2pt $n_{\rm src}$=349} 
    & \multicolumn{3}{c}{Nucleon 2pt $n_{\rm src}$=650} 
    & \multicolumn{3}{c}{Nucleon 2pt $n_{\rm src}$=368}
    & \multicolumn{3}{c}{Nucleon 2pt $n_{\rm src}$=467} \\
\end{tabular}
\end{ruledtabular}
\end{table*}

\begin{table*}[!htp]
\caption{Statistics used for the disconnected loops. In the first row we give the name of the ensemble and in the
  second the number of configurations analyzed per ensemble. For each ensemble, we give from left to right: i) the
  number of deflated eigenvectors $N_{\rm defl}$, ii) the number of stochastic sources $N_r$, iii) the number of
  Hadamard vectors $N_{\rm Had}$, and iv) the total number of computed vectors, $N_{\rm vect}$, which after color and
  spin dilution are obtained via $12\times N_r\times N_{\rm Had}$.}
\label{tbl:Stats-disc}
\begin{ruledtabular}
\renewcommand{\arraystretch}{1.0}
\begin{tabular}{c cccc cccc cccc cccc}
    & \multicolumn{4}{c}{{cB211.072.64 (B64)}} 
    & \multicolumn{4}{c}{{cC211.060.80 (C80)}} 
    & \multicolumn{4}{c}{{cD211.054.96 (D96)}}
    & \multicolumn{4}{c}{{cE211.044.112 (E112)}} \\ 
    & \multicolumn{4}{c}{749 configurations} 
    & \multicolumn{4}{c}{400 configurations} 
    & \multicolumn{4}{c}{493 configurations}
    & \multicolumn{4}{c}{467 configurations} \\ 
    \cmidrule(lr){2-5} \cmidrule(lr){6-9} \cmidrule(lr){10-13} \cmidrule(lr){14-17} 
    {Flavor} 
    & $N_{\rm defl}$ & $N_r$ & $N_{\rm Had}$ & $N_{\rm vect}$  
    & $N_{\rm defl}$ & $N_r$ & $N_{\rm Had}$ & $N_{\rm vect}$  
    & $N_{\rm defl}$ & $N_r$ & $N_{\rm Had}$ & $N_{\rm vect}$
    & $N_{\rm defl}$ & $N_r$ & $N_{\rm Had}$ & $N_{\rm vect}$  \\ 
    \hline
    Light
    & 0 & 1  & 512 & 6144
    & 0 & 1  & 512 & 6144
    & 0   & 8  & 512 & 49152
    & 0 & 1  & 512 & 6144  \\
    Strange
    & 0   & 2  & 512 & 12288
    & 0   & 4  & 512 & 24576
    & 0   & 4  & 512 & 24576
    & 0   & 2  & 512 & 12288 \\
    Charm
    & 0   & 12 & 32  & 4608
    & 0   & 1  & 512 & 6144
    & 0   & 1  & 512 & 6144
    & 0   & 1  & 512 & 6144  \\
\end{tabular}
\end{ruledtabular}
\end{table*}

\section{Correlation functions and ratios}
\label{sec:corr}

The two-point function of the nucleon is
\begin{align}
  C(\Gamma_0,\vec p;t_s)&=\sum_{\vec x_s}e^{-i\vec x_s\cdot\vec p}\nonumber\\
  &\quad\times{\rm Tr}\big[\Gamma_0\braket{{\cal J}_N(t_s,\vec x_s)\bar{\cal J}_N(0,\vec 0)}\big],
  \label{eq:twop}
\end{align}
where we take the source at the origin, $t_s$ and $\vec x_s$ are the sink coordinates, $\Gamma_0=\frac12(1+\gamma_0)$ is the unpolarized, positive-parity projector, acting on the Dirac indices of the nucleon interpolating fields, given by
\begin{equation}
  {\cal J}^\sigma_N(t,\vec x)=\epsilon_{abc}\,u^\sigma_a(x)\big(u_b^T(x)\,{\cal C}\gamma_5\,d_c(x)\big),
  \label{eq:IntField}
\end{equation}
with $x=(t,\vec x)$ and ${\cal C}$ the charge-conjugation matrix. The quark fields are Gaussian smeared~\cite{Gusken:1989ad,Alexandrou:1992ti} with APE-smeared gauge links~\cite{APE:1987ehd}, tuned to a nucleon smearing radius of about $0.5$~fm~\cite{Alexandrou:2024ozj}. The three-point function of the scalar current $S_q=\bar qq$ of flavor $q$ is
\begin{align}
  C_S^q(\Gamma_0,\vec q,\vec p^{\,\prime};t_s,\tins)&=\sum_{\vec x_s,\vec x_{\rm ins}}e^{i\vec x_{\rm ins}\cdot\vec q}\,e^{-i\vec x_s\cdot\vec p^{\,\prime}}\nonumber\\
  &\hspace{-7em}\times{\rm Tr}\big[\Gamma_0\braket{{\cal J}_N(t_s,\vec x_s)S_q(\tins,\vec x_{\rm ins})\bar{\cal J}_N(0,\vec 0)}\big],
  \label{eq:threep}
\end{align}
where $\vec p^{\,\prime}$ is the momentum at the sink and the momentum at the source $\vec{p}=0$, resulting in $\vec q=-\vec p^{\,\prime}$. Since we extract the charges in the forward limit, we take $\vec q=0$ and work in the rest frame of the nucleon. For the light quarks we use the isospin combinations $u\pm d$, which renormalize multiplicatively as given in Eq.~(\ref{eq:twist}) and has different excited-state channels as compared to the singlet, as explained in Sec.~\ref{sec:excited}. The $C_S^q$ three-point functions can be decomposed into connected and disconnected contributions. The connected three-point functions use the \textit{fixed-sink} method, which requires a new set of sequential inversions for each $t_s$ but gives all insertion times $\tins$ between sink and source at once.
In the disconnected quark three-point functions, the contracting the fermion fields of the current gives rise to a closed quark loop. For each gauge configuration, the disconnected contributions  are built from the nucleon correlator $G_N(t_s;x_{\rm src})$ with the source at $x_{\rm src}=(t_{\rm src},\vec x_{\rm src})$ and the zero-momentum loop $L_q(t)=-\sum_{\vec x}{\rm Tr}\,[D_q^{-1}(x,x)]$, $x=(t,\vec x)$, where the trace of the quark propagator is over spin and color, see  Eq.~(\ref{eq:loop_twisted}) for the case of light quarks. For each source, we multiply the nucleon correlator with the loop at the insertion time $t_{\rm src}+\tins$ and average over the $n_{\rm src}$ source positions $x_{\rm src}$ of the configuration as given in Table~\ref{tbl:Stats},
\begin{align}
  C_S^{{\rm disc},q}(\Gamma_0,\vec 0;t_s,\tins)&=\Big\langle\frac{1}{n_{\rm src}}\sum_{x_{\rm src}}G_N(t_s;x_{\rm src})\nonumber\\
  &\quad\times L_q(t_{\rm src}+\tins)\Big\rangle,
  \label{eq:c3disc}
\end{align}
where $\braket{\cdots}$ is the ensemble average. By translational invariance the ensemble average of $G_N$ is the two-point function of Eq.~(\ref{eq:twop}), $C(\Gamma_0,\vec 0;t_s)$, with the source at the origin, and Eq.~(\ref{eq:c3disc}) is the disconnected contraction of Eq.~(\ref{eq:threep}). Since the loop is computed on every time slice as explained in Appendix~\ref{app:oneend} and $G_N$ is available at every $t_s$, the strange and charm three-point functions are available at every $t_s$ and $\tins$. For  the light quark three-point functions, since we add the disconnected to the connected, we only use the $t_s$ and $\tins$  of the connected in Eq.~(\ref{eq:ratio_isoscalar}).

For each current we form a ratio of the three-point to the two-point function. The connected parts are divided by the source-matched two-point function $C^{\rm src}(\Gamma_0,\vec 0;t_s)$, computed with the same source positions as the connected three-point function of separation $t_s$, and the disconnected parts by the high-statistics two-point function $C(\Gamma_0,\vec 0;t_s)$ with which the loop is correlated.
The gives for the light isoscalar current $\bar uu+\bar dd$, the isovector current $\bar uu-\bar dd$ and the strange and charm currents 
\begin{subequations}
\label{eq:ratio}
\begin{align}
  R_{u+d}(t_s,\tins)&=\frac{C_S^{{\rm conn},u+d}(\Gamma_0,\vec 0;t_s,\tins)}{C^{\rm src}(\Gamma_0,\vec 0;t_s)}\nonumber\\
  &\quad+\frac{C_S^{{\rm disc},u+d}(\Gamma_0,\vec 0;t_s,\tins)}{C(\Gamma_0,\vec 0;t_s)}-\braket{L_{u+d}},\label{eq:ratio_isoscalar}\displaybreak[0]\\
  R_{u-d}(t_s,\tins)&=\frac{C_S^{{\rm conn},u-d}(\Gamma_0,\vec 0;t_s,\tins)}{C^{\rm src}(\Gamma_0,\vec 0;t_s)},\label{eq:ratio_isovector}\displaybreak[0]\\
  R_s(t_s,\tins)&=\frac{C_S^{{\rm disc},s}(\Gamma_0,\vec 0;t_s,\tins)}{C(\Gamma_0,\vec 0;t_s)}-\braket{L_s},\label{eq:ratio_strange}\displaybreak[0]\\
  R_c(t_s,\tins)&=\frac{C_S^{{\rm disc},c}(\Gamma_0,\vec 0;t_s,\tins)}{C(\Gamma_0,\vec 0;t_s)}-\braket{L_c},\label{eq:ratio_charm}
\end{align}
\end{subequations}
where $C_S^{{\rm conn},u\pm d}=C_S^{{\rm conn},u}\pm C_S^{{\rm conn},d}$, with the current inserted on the up and on the down quark lines of the nucleon, and $\braket{L_q}$ is the vacuum expectation value of the loop. Its subtraction removes the vacuum contribution: the nucleon mass is the energy of the nucleon relative to the vacuum, and the charge measures how this energy difference changes with the quark mass.
The isovector current has no disconnected contribution in the isospin limit, and the strange and charm currents have no connected contribution, since the nucleon interpolator contains no strange or charm valence quarks. At large time separations every ratio approaches the bare matrix element, $R_q\to\braket{N|\bar qq|N}_{\rm bare}$.

The renormalization is done in the twisted basis $\chi^T = (\chi^+, \chi^-)$, in which the lattice action is written, that  follows from the chiral rotation $\psi=e^{i\omega\gamma_5\tau^3/2}\chi$ that relates a doublet of quarks  in the physical basis to that of the twisted basis.  At maximal twist, $\omega=\pi/2$, the light isoscalar and isovector scalar currents become, respectively
\begin{equation}
  \bar\psi\psi=i\,\bar\chi\gamma_5\tau^3\chi,\qquad \bar\psi\tau^3\psi=i\,\bar\chi\gamma_5\chi,
  \label{eq:twist}
\end{equation}
where $\psi^T=(u, d)$, so that the  isoscalar current in the physical basis is renormalized with the nonsinglet factor $Z_P^{ns}$ of the pseudoscalar current in twisted basis and the isovector current in the physical basis with the singlet factor $Z_P^{s}$. In particular, the singlet--nonsinglet mixing that affects the isoscalar scalar current with Wilson-clover fermions~\cite{Gupta:2021ahb} does not arise for $\sigma_{\pi N}$. Since the twisted mass renormalizes with the inverse of the same factor, $m_\ell^R=\mu_\ell/Z_P^{ns}$, the sigma term $\sigma_{\pi N}=m_\ell^R\gS{u+d,R}=\mu_\ell\,R_{u+d}$ is the product of the bare mass and the bare matrix element and needs no renormalization~\cite{Alexandrou:2019brg,Alexandrou:2024ozj}. The Osterwalder--Seiler strange and charm quarks come in valence pairs with twisted masses $\pm\mu_s$ and $\pm\mu_c$. Averaged over the pair, the scalar current of each flavor is, as in Eq.~(\ref{eq:twist}), the nonsinglet pseudoscalar current of the pair in the twisted basis, so that it renormalizes with $Z_P^{ns}$ and the valence mass with its inverse, and with the bare masses $\mu_s$ and $\mu_c$ of Table~\ref{tab:masses} the products $\sigma_{s,c}=\mu_{s,c}R_{s,c}$ are again renormalization-group invariant. The charges themselves require the renormalization factors, which are discussed in Sec.~\ref{sec:renormalization}.

\section{Analysis of Correlators}
\label{sec:excited}

In the nucleon  rest frame, the spectral decompositions of the two- and three-point functions are
\begin{align}
  C(\Gamma_0,\vec 0;t_s)&=\sum_{n=0}^{\infty}c_n\,e^{-E_nt_s},\label{eq:spectral}\\
  C_S^q(\Gamma_0,\vec 0;t_s,\tins)&=\sum_{n,m=0}^{\infty}A^{n,m}e^{-E_n(t_s-\tins)-E_m\tins},\nonumber
\end{align}
with the overlap terms $c_n={\rm Tr}[\Gamma_0\braket{{\cal J}_N|n}\braket{n|\bar{\cal J}_N}]$ and $A^{n,m}={\rm Tr}[\Gamma_0\braket{{\cal J}_N|n}\braket{n|S_q|m}\braket{m|\bar{\cal J}_N}]$, where $\braket{{\cal J}_N|n}\equiv\braket{\Omega|{\cal J}_N|n}$ and $n$ is a state with the quantum numbers of the nucleon of energy $E_n$ and $n=0$ corresponds to the nucleon. Keeping the nucleon energy and one effective excited state, whose energy gap may differ between the three- and the two-point function, i.e. $\Delta E_{\rm 2pt} \neq \Delta E_{\rm 3pt}$, the ratio $R_{q,j}$ of Eq.~(\ref{eq:ratio}) for the current $q$ and ensemble $j$, multiplied by its renormalization factor $Z_{P,j}$, becomes
\begin{align}
  Z_{P,j}R_{q,j}(t_s,\tins)&=\frac{{\cal C}_{q,j}(t_s,\tins)}{1+r_{1,j}e^{-\dEtwoj(a_j)t_s}},\label{eq:fit}\\
  {\cal C}_{q,j}(t_s,\tins)&=g_{S,j}^{q}(a_j)+B_j\,e^{-\dEthreej(a_j)t_s}\nonumber\\
  &\hspace{-4.5em}+A_j\big(e^{-\dEthreej(a_j)\tins}+e^{-\dEthreej(a_j)(t_s-\tins)}\big),\nonumber
\end{align}
where $g_{S,j}^{q}(a_j)=Z_{P,j}A_j^{0,0}/c_{0,j}$ is the renormalized scalar charge on ensemble $j$, with lattice spacing $a_j$, and $c_{n,j}$ and $A_j^{n,m}$ are the overlap terms of Eq.~(\ref{eq:spectral}) for that ensemble. We use the nonsinglet and singlet renormalization functions to appropriately renormalize the corresponding matrix elements, see Sec.~\ref{sec:renormalization}. Multiplying instead  the bare matrix elements with the bare quark mass $\mu_{q,j}$ gives the nucleon sigma terms  $\sigma_{q,j}(a_j)$ of Ref.~\cite{Alexandrou:2026sigma}. For ensemble $j$, $\dEtwoj$ and $\dEthreej$ are the energy gaps of the two- and the three-point functions, $r_{1,j}=c_{1,j}/c_{0,j}$ is the overlap ratio of the first excited state to the nucleon in the two-point function, and $A_j=Z_{P,j}A_j^{0,1}/c_{0,j}=Z_{P,j}A_j^{1,0}/c_{0,j}$ and $B_j=Z_{P,j}A_j^{1,1}/c_{0,j}$ are the transition and excited-state amplitudes. The excited state that dominates the two-point function need not dominate the three-point function, since $A^{n,m}$ also contains the matrix element $\braket{n|S_q|m}$. In a box of $L\simeq5.5$~fm at the physical pion mass, the lowest states with the quantum numbers of the nucleon, $I(J^P)=\frac12(\frac12^+)$ at zero momentum, are not the Roper resonance, which is about $500$~MeV higher than the nucleon mass, but multihadron states. Specifically, the $N\pi\pi$ is at energy $2m_\pi\approx275$--$280$~MeV above $m_N$ and it is the lowest lying state, see Table~\ref{tab:levels}. The $N\pi$ has the parity of the nucleon only in a $p$ wave and the lowest  $N(\vec p)\pi(-\vec p)$ level with $|\vec p|=2\pi/L$ is $290$--$310$~MeV above $m_N$. Which states dominate the three-point function depends on the current. The isoscalar current has the quantum numbers $I^G(J^{PC})=0^+(0^{++})$, which correspond to those of the $\sigma$ meson and thus can couple to the  isoscalar $s$-wave $N\pi\pi$~\cite{Gupta:2021ahb}. The isovector current carries the quantum numbers $1^-(0^{++})$ of the $a_0(980)$. Its negative $G$ parity forbids it to create a pion pair, so it does not couple directly to the $N\pi\pi$ states~\cite{Gupta:2021ahb}. It can create a $\pi\eta$ pair, the decay channel of the $a_0(980)$, so that the lowest multihadron state it creates directly is $N\pi\eta$, with an energy $m_\pi+m_\eta\approx685$~MeV above $m_N$, see Table~\ref{tab:levels}. In both isovector and isoscalar channels, we do not set $\dEthreej(a_j)=\dEtwoj(a_j)$ but fit  $\dEthreej(a_j)$ together with the other three-point function parameters in the numerator of the ratio, without the usage of priors.

\begin{table}[!htp]
\caption{Lowest noninteracting multihadron levels above the nucleon at rest on each ensemble that the currents create directly: the $N\pi\pi$ threshold at $2m_\pi$ for the isoscalar current and the $N\pi\eta$ threshold at $m_\pi+m_\eta$ for the isovector current, in MeV, together with the energy gap $\dEtwo$ determined from the two-point function when performing the global fit to the effective mass, see also Table~\ref{tab:twopt}. The levels use the pion mass of each ensemble and the physical $\eta$ mass~\cite{ParticleDataGroup:2026mpi}; their uncertainties, at most a few MeV, are negligible compared with those of the gaps and are not shown. {The last two columns give the three-point gaps $\dEthreej$ of the single-ensemble fits of the light isoscalar and the isovector ratios, averaged over the fit windows like the charges, with the statistical error and the spread over the windows added in quadrature. The windows are the insertion cuts for the isoscalar ratio and the two values of $\tslow$ for the isovector ratio.}}
\label{tab:levels}
\small
\begin{ruledtabular}
\begin{tabular}{lccccc}
Ensemble & $N\pi\pi$ & $N\pi\eta$ & $\dEtwo$ & $\dEthreej^{u+d}$ & $\dEthreej^{u-d}$ \\
\hline
B64  & 280 & 688 & 539(56) & 445(66) & 881(332) \\
C80  & 274 & 685 & 584(45) & 412(68) & 1066(159) \\
D96  & 280 & 688 & 620(48) & 379(74) & 1226(291) \\
E112 & 274 & 685 & 642(56) & 364(74) & 837(310) \\
\end{tabular}
\end{ruledtabular}
\end{table}

The parameters of the denominator of Eq.~(\ref{eq:fit}), $r_{1,j}$ and $\dEtwoj$, come from a correlated two-state fit of the effective mass $m_{{\rm eff},j}(t)=\log[C(\Gamma_0,\vec 0;t)/C(\Gamma_0,\vec 0;t+1)]$,
\begin{equation}
  m_{{\rm eff},j}(t)=E_{0,j}(a_j)+\log\frac{1+r_{1,j}e^{-\dEtwoj(a_j)t}}{1+r_{1,j}e^{-\dEtwoj(a_j)(t+1)}}.
  \label{eq:meff}
\end{equation}
Fitted separately for each ensemble using $t_{\rm min}=0.48$--$0.57$~fm, it gives the nucleon masses of Table~\ref{tab:ensemble} and the two-point input of the two-step procedure as explained in Sec.~\ref{sec:twostep}.  We also extract these energies using a one-step procedure  where the effective masses and continuum limit are performed simultaneously as explained in  Sec.~\ref{sec:global}.

For all fits considered we minimize the fully correlated $\chi^2$, with the covariance of the fitted points estimated from the Monte Carlo data and the independent Markov chains of each ensemble treated as replica. Statistical errors are computed with the $\Gamma$-method~\cite{Wolff:2003sm} as implemented in \texttt{pyerrors}~\cite{Joswig:2022qfe}. The two-point input enters as a correlated observable, so its error propagates into every ratio point. A fit window $(\tslow,\tcut)$ contains the separations $\tslow\le t_s\le\tsmax$ and, at each $t_s$, the insertion times $\tcut\le\tins\le t_s-\tcut$, with at least two points on either side of the midpoint $t_s/2$.

All ratios are symmetric under $\tins\to t_s-\tins$ up to statistical errors. We fit the light isoscalar and the isovector ratios, Eqs.~(\ref{eq:ratio_isoscalar}) and~(\ref{eq:ratio_isovector}), over both halves of the window with the same symmetric fit function. The correlated $\chi^2$ includes the correlation of each mirror pair. The difference of the two halves vanishes on average and, through its correlation with their sum, can reduce the statistical error, and the doubled number of points makes the goodness-of-fit test more stringent. Symmetrizing the isovector ratio gives $\gS{u-d}=1.06(21)(2)$, consistent with the full-window result. The disconnected strange and charm ratios given in Eqs.~(\ref{eq:ratio_strange}) and~(\ref{eq:ratio_charm}) are available at every $t_s$ and $\tins$, and  their full window contains more than twice as many points as that of the connected ratios. The covariance matrix  is poorly determined, and the correlated fits with an $a^2$ term become unstable. We therefore symmetrize these two ratios, $R_q(t_s,\tins)\to\frac12[R_q(t_s,\tins)+R_q(t_s,t_s-\tins)]$, which roughly halves the number of points, and fit only the independent half, $\tins\le t_s/2$.

The term $B_j\,e^{-\dEthreej t_s}$, which describes transitions between excited states, is kept free for the isoscalar and isovector ratios, where the  data are accurate enough to resolve it. We set   $B_j=0$ for the strange ratio, where it is not resolved. For the charm ratio no excited-states are visible within errors, and we fit a constant to the separations $\tslow\le t_s\le\tsmax$ that are large enough for the plateau to be stable, see Sec.~\ref{sec:global} and Appendix~\ref{app:single}. For a given separation, the data are  strongly correlated and therefore we first average within the plateau region  and then fit one constant simultaneously to the averages rather than fitting each separation separately and averaging the results. 

\section{Continuum limit}
\label{sec:analysis}

We consider  two approaches for the continuum limit in agreement with the analysis of the nucleon sigma terms of Ref.~\cite{Alexandrou:2026sigma}: (i) a two-step procedure, in which the ratio is fitted for each ensemble separately and the continuum limit of the results is taken afterwards, and (ii) a global fit of the four ensembles, which extrapolates the ratios to the continuum in one step. In both cases, we include a term linear in $a^2$ for all charges except for $\gS{c}$, where a slope cannot be resolved. For every fit window $(\tslow,\tcut)$, defined in Sec.~\ref{sec:excited}, or in the two-step procedure every combination of the windows of the four ensembles, is extrapolated to the  continuum limit. These values are then averaged  with equal weight rather than with a weight based on their $\chi^2$, the central value being their mean and the systematic error their spread, see Secs.~\ref{sec:twostep} and~\ref{sec:global}. For our final values we quote the global fit results, which take the correlation between $\gS{}(a)$ and the energy gap into account.

\subsection{Two-step procedure}
\label{sec:twostep}

For each ensemble $j$ we first fit the effective mass with Eq.~(\ref{eq:meff}), which gives the parameters $r_{1,j}$ and $\dEtwoj$ of the denominator of Eq.~(\ref{eq:fit}). With these as input, we then fit the ratio of each ensemble separately, as detailed in Appendix~\ref{app:single}.  We choose  $\tslow$ for each ensemble so that  $g_{S,j}^{q}$ is stable and we use  two to four values of $\tcut$. For the light isoscalar and the isovector ratios the fits use $\tslow\approx0.8$~fm, for which we find that two states describe well the data (for the isovector ratio on E112 $\tslow=0.98$~fm, since at $0.83$~fm the gap is not resolved), and use separations up in the range $1.25$--$1.36$~fm for each gauge ensemble, with insertion cuts  $0.10 <\tcut< 0.28$~fm. The isovector ratio is fitted using $\tcut\approx0.16$~fm, for the reason given in Sec.~\ref{sec:global}, so that two-states fits adequately describe the data. Since its cut is fixed, we vary $\tslow$ instead and use the chosen $\tslow$ and the next larger separation of each ensemble as its two fit windows. The energy gaps $\dEthreej^{u+d}$ and $\dEthreej^{u-d}$ of the  isoscalar and isovector fits, listed in Table~\ref{tab:levels}, are compatible across the ensembles: any two of them differ by at most $0.8$ standard deviations for the  isoscalar and $1.4$ for the isovector current. %
Unlike single-hadron energies, whose finite-volume corrections are exponentially suppressed, multihadron energies depend on $L$ through powers of $1/L$: near threshold, interactions shift a level from its noninteracting value by an amount that falls off at least as fast as $1/L^3$~\cite{Luscher:1986pf,Beane:2007qr}. For a two-particle  energy gap  with scaling  as $1/L^3$ would result in  $21$--$23\%$ larger energy for the  B64 with $L=5.10$~fm, compared to that  for the other ensembles, with $L=5.44$--$5.47$~fm. The fitted gaps of the single-ensemble fits have errors of $12$--$22\%$ for the isoscalar and $13$--$46\%$ for the isovector current, so that a dependence on $L$ of this size cannot be resolved. %
 The ratio for the strange insertion is fitted from $\tslow=0.68$--$0.82$~fm with  $0.07<\tcut<0.29$~fm. The  ratio for the charm insertion is fitted with a constant using $\tslow=1.27$--$1.37$~fm and  $0.39<\tcut<0.57$~fm. For each ensemble the fit windows differ only in $\tcut$, at the chosen $\tslow$ and two-point fit range, and all are fitted with the same fit function. We take the continuum limit for each variation of fit ranges and only average over the continuum extrapolated values.   For every combination of fit ranges denoted by $w=1,\dots,N_w$ of the windows of the four ensembles, one window per ensemble, we fit the charges $g_{S,j}^{q}$ with their fit errors linearly in $a^2$, $\gS{q}(a)=\gS{q}+b\,a^2$, for all four charges. With $g_w$ and $\delta g_w$ the continuum value of combination $w$ and its error, the result is the mean over the combinations, $\bar g=\frac{1}{N_w}\sum_wg_w$, with the root mean square of the fit errors, $\big(\frac{1}{N_w}\sum_w\delta g_w^2\big)^{1/2}$, as statistical error and the standard deviation over the combinations, $\big(\frac{1}{N_w}\sum_w(g_w-\bar g)^2\big)^{1/2}$, as systematic error. The slope $b$ is averaged in the same way. All combinations are weighted equally. Since the slopes $b$ are compatible with zero, as can be seen in Table~\ref{tab:charges} and in Fig.~\ref{fig:charges} for each ensemble, we also fit a constant to the isovector, isoscalar and strange charges. The linear and the constant extrapolations are separate results and are not averaged. For display, Table~\ref{tab:charges} and Fig.~\ref{fig:charges} give the charge of each ensemble averaged over its windows in the same way, with the statistical and systematic errors added in quadrature; these averages do not enter the continuum limit. 

\subsection{One-step procedure}
\label{sec:global}

\begin{figure}[htbp!]
  \includegraphics[width=\columnwidth]{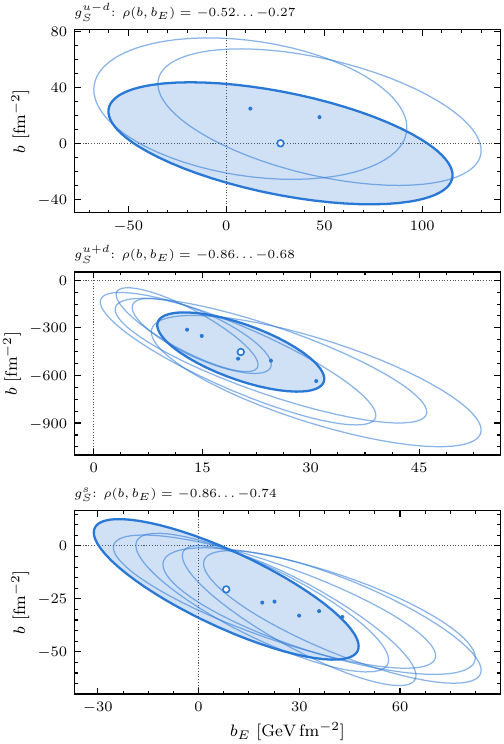}
  \caption{Correlation of the slopes of the $a^2$ terms of the global fits: the slope $b_E$ of the energy gap $\dEthree$ against the slope $b$ of the charge, for $\gS{u-d}$, $\gS{u+d}$ and $\gS{s}$ (top to bottom). Each ellipse is the $\Delta\chi^2=1$ contour of the statistical covariance of $(b_E,b)$ in one fit window, so that its projections give their statistical errors, and the dots are the central values. The filled ellipse is the window for the results shown in Fig.~\ref{fig:ratios}. Dotted lines: $b=0$ and $b_E=0$. Above each panel: the range of the correlation coefficient $\rho(b,b_E)$ over the fitting windows.}
  \label{fig:slopecorr}
\end{figure}

In the one-step procedure, the parameters that describe physical quantities, namely the  charges and of the energy gaps, are shared across all four ensembles, while the overlaps are separate fit parameters for each ensemble. In Eq.~(\ref{eq:fit}) we include an $a^2$-dependence explicitly by setting $g_{S,j}^{q}=\gS{q}(a_j)$ and $\dEthreej^{q}=\dEthree^{q}(a_j)$, with
\begin{equation}
  \gS{q}(a)=\gS{q}+b^{q}\,a^2,\qquad \dEthree^{q}(a)=\dEthree^{q}+b_E^{q}\,a^2.
  \label{eq:global} 
\end{equation}
Since we multiply the ratio of each ensemble by its renormalization factor $Z_{P,j}$, $\gS{q}(a)$ is the renormalized charge in the $\MSbar$ scheme at $2$~GeV. This procedure is also employed in the analysis of the sigma terms in the companion letter~\cite{Alexandrou:2026sigma}. Each current is fitted separately, with its own gap $\dEthree^{q}$ and slopes $b^{q}$ and $b_E^{q}$, since the states that dominate the three-point function for the different channels differ, as discussed in Sec.~\ref{sec:excited}. Elsewhere we omit the label $q$ on these parameters where the current is clear from the context. For the isoscalar and strange currents, $\dEthree^{u+d}$ and $\dEthree^{s}$ should reflect the $N\pi\pi$ gap with possible contamination from higher states, and for the isovector current $\dEthree^{u-d}$ the $N\pi\eta$ gap and higher states. The noninteracting thresholds of these states do not depend on $L$, since all particles are at rest, and so we parameterize the energy gap by giving it an $a^2$-dependence only. %
We note that the two-step procedure, which fits each ensemble with its own energy gap, making no assumption about any residual volume dependence of even higher states  gives compatible values for the charges. In addition,   global fits without B64, which has a smaller spatial extent, yield consistent results. The slopes $b$ and $b_E$ are anticorrelated, as shown in Fig.~\ref{fig:slopecorr}: over the fit windows their correlation coefficient ranges from $-0.68$ to $-0.86$ for the isoscalar and from $-0.74$ to $-0.86$ for the strange, and from $-0.27$ to $-0.52$ for the isovector. Besides using linear in $a^2$ terms, we also fit  with omitting and cutoff effect on the $\gS{}$ and $\dEthree$, yielding  an independent  result. We note that we do  not average with the one obtained by including linear in $a^2$ terms.

\begin{figure*}[htbp!]  \includegraphics[width=\textwidth]{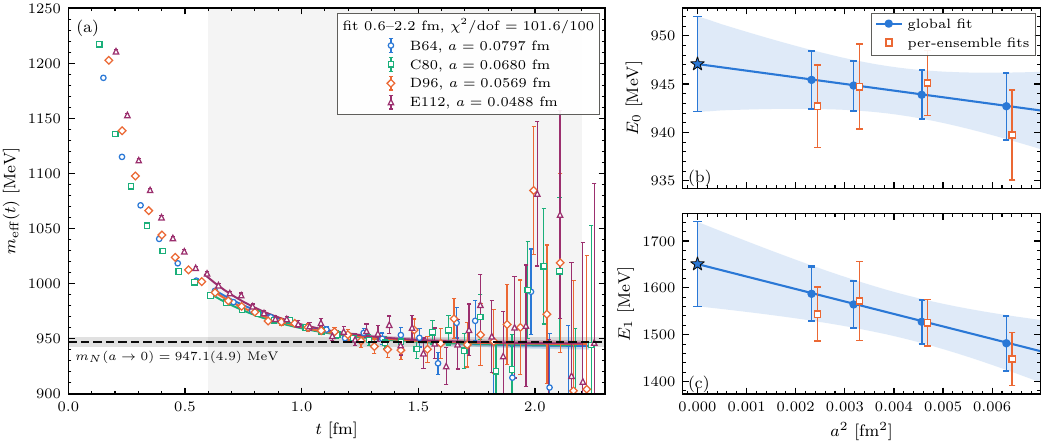}
  \caption{Global fits to the effective masses. Left: Effective mass of the four ensembles with the fit curves and bands determined in the window $0.6\le t\le2.2$~fm. The dashed line and the gray band show the continuum value of $m_N$ and its error.  Right panels: Results on the  ground-state energy $m_N(a)$ (top)  and the first excited energy $E_1(a)$ (bottom) versus  $a^2$. The filled blue circles show the values extracted by performing the global fit with the continuum value shown by the  star and the open squares the values extracted by separate two-state fits to each ensemble.}
  \label{fig:twopt}
\end{figure*}

We use the parameters $r_{1,j}$ and $\dEtwoj(a_j)$ determined from a one-step fitting procedure of the effective masses of Eq.~(\ref{eq:meff}) across the four ensembles as input in the ratios. For the global effective mass fits we use  $0.6\le t\le2.2$~fm with  $m_N(a)=m_N+d_0a^2$ and $E_1(a)=E_1+d_1a^2$ and a separate overlap ratio $r_{1,j}$ for each ensemble. The resulting fit, shown in Fig.~\ref{fig:twopt}, has $\chi^2/{\rm dof}=101.6/100$ and gives $m_N=947.1(4.9)$~MeV and $E_1=1651(90)$~MeV in the continuum. The slopes, $d_0=-0.7(1.1)$~GeV\,fm$^{-2}$ and $d_1=-27(18)$~GeV\,fm$^{-2}$, are compatible with zero within $0.6$ and $1.5$ standard deviations. At the coarsest lattice spacing they shift $m_N$ by $-4(7)$~MeV and $E_1$ by $-170(110)$~MeV.  We find $\dEtwo=540$--$640$~MeV across the four ensembles, and $704(86)$~MeV in the continuum limit as given in Table~\ref{tab:twopt}. It lies well above the multihadron levels, as expected for the  first excited state extracted from the nucleon effective mass, which receives contributions from the Roper resonance and higher states. 

\begin{table}[!htp]
\caption{The nucleon mass $m_N$ and first excited energy $E_1$ determined via the global fit to the effective mass at the lattice spacing of each ensemble, their difference $\dEtwo$ and the overlap ratio $r_1$. The last row gives the corresponding continuum values, with the error of $\dEtwo$ from the correlated difference of $E_1$ and $m_N$. The overlap ratio is a separate parameter on each ensemble and has no continuum limit.}
\label{tab:twopt}
\footnotesize\setlength{\tabcolsep}{2pt}
\begin{ruledtabular}
\begin{tabular}{lccccc}
Ensemble & $t/a$ & $m_N$ [MeV] & $E_1$ [MeV] & $\dEtwo$ [MeV] & $r_1$ \\
\hline
B64  & 8--28  & 942.7(3.5) & 1482(59) & 539(56) & 0.651(36) \\
C80  & 9--32  & 943.9(2.5) & 1528(47) & 584(45) & 0.584(23) \\
D96  & 11--39 & 944.8(2.6) & 1565(51) & 620(48) & 0.650(34) \\
E112 & 12--45 & 945.4(3.0) & 1587(58) & 642(56) & 0.785(42) \\
\hline
$a\to0$ & & 947.1(4.9) & 1651(90) & 704(86) & \\
\end{tabular}
\end{ruledtabular}
\end{table}

The continuum values are the parameters that minimize the global $\chi^2$, which is the sum of the correlated $\chi^2$ of the four ensembles,
\begin{align}
  \chi^2(\bm\theta)&=\sum_{j=1}^{4}\sum_{k,l}\varepsilon_{j,k}(\bm\theta)\,\big(C_j^{-1}\big)_{kl}\,\varepsilon_{j,l}(\bm\theta),\label{eq:chi2}\\
  \varepsilon_{j,k}(\bm\theta)&=\big(1+r_{1,j}e^{-\dEtwoj(a_j)t_{s,k}}\big)Z_{P,j}R_{q,j}(t_{s,k},t_{{\rm ins},k})\nonumber\\
  &\quad-{\cal C}_{q,j}(t_{s,k},t_{{\rm ins},k};\bm\theta),\nonumber\\
  {\cal C}_{q,j}&=\gS{q}+b\,a_j^2+B_j\,e^{-\dEthree(a_j)t_s}\nonumber\\
  &\quad+A_j\big(e^{-\dEthree(a_j)\tins}+e^{-\dEthree(a_j)(t_s-\tins)}\big),\nonumber
\end{align}
where $k$ and $l$ label the points $(t_{s,k},t_{{\rm ins},k})$ within the fit window for ensemble $j$. The residual $\varepsilon_{j,k}$ compares the renormalized ratio, multiplied by the denominator of Eq.~(\ref{eq:fit}), with the corresponding numerator ${\cal C}_{q,j}$, including the $a^2$ dependence of Eq.~(\ref{eq:global}). For the light isoscalar and isovector currents, the fit has twelve parameters, $\bm\theta=(\gS{q},b,\dEthree,b_E,A_1,\dots,A_4,B_1,\dots,B_4)$. For the strange current, we set $B_j=0$, leaving eight parameters. For the charm current no excited state is resolved, and ${\cal C}_{c,j}$ reduces to the charge alone, fitted to the means over the insertion window of each separation, i.e. we take ${\cal C}_{c,j}=\gS{c}$ as our preferred analysis. We also check consistency by allowing ${\cal C}_{c,j}=\gS{c}+b\,a_j^2$ as a check. In contrast,  for all other channels, we take the linear in $a^2$ form as the preferred continuum extrapolation whereas omitting cutoff effects is done as a check. 

The covariance matrix used to weight the normalized data points $y_{j,k}$ for ensemble $j$, the first term of $\varepsilon_{j,k}$ in Eq.~(\ref{eq:chi2}), is $(C_j)_{kl}=\sigma_{j,k}\,\rho_{j,kl}\,\sigma_{j,l}$, where $\rho_j$ is the correlation matrix estimated from the configurations of that ensemble and $\sigma_{j,k}$ are the $\Gamma$-method errors, which account for autocorrelations. The measurements for different ensembles are independent. The normalization parameters $r_{1,j}$ and $\dEtwoj(a_j)$, however, come from the global fit of the effective masses  and therefore depend on the two-point functions of all four ensembles.  The normalized points $y_{j,k}$ of ensemble $j$ also fluctuate with the configurations of the other ensembles, which correlates the points of different ensembles. 
To keep the weights block diagonal, we construct $C_j$ only from the fluctuations of $y_{j,k}$ on the configurations of ensemble $j$. The errors of the fit parameters, in contrast, include all fluctuations, also those of the from the other ensembles included, see Appendix~\ref{app:globalfit} for more details. The renormalization functions $Z_{P,j}$ enter the fit with their central values, since they are determined independently of the ratios; their error is added in quadrature to the continuum results.   No prior terms are included in $\chi^2$.

The fit windows are chosen in physical units and applied to all four ensembles. For each choice of $\tslow$, $\tsmax$ and $\tcut$, we include points satisfying
\begin{equation*}
  \tslow\le t_s\le\tsmax,\qquad
  \tcut\le\tins\le t_s-\tcut.
\end{equation*}
The choices for each charge are as follows:\\
For the isoscalar charge $\gS{u+d}$, we use six windows, obtained from all combinations of
\begin{equation*}
\begin{aligned}
  \tslow&\in\{0.8,0.9\}~\mathrm{fm},\\
  \tcut&\in\{0.16,0.20,0.24\}~\mathrm{fm},\\
  \tsmax&=1.30~\mathrm{fm}.
\end{aligned}
\end{equation*}
We use the same maximum value of $t_s$ for all ensembles. We take the maximum value of  $t_s$ to be $1.22$--$1.28$~fm.  This choice yields a good description  to the data when using two-state fits across ensembles. Taking a larger value of $t_s$  $1.42$~fm,  lowers the $p$-values and yields statistically consistent results for the charges.%
For the strange charge $\gS{s}$, we use the same $\tslow$ and $\tcut$, with a smaller maximum value of $t_s$, giving six windows:
\begin{equation*}
\begin{aligned}
  \tslow&\in\{0.8,0.9\}~\mathrm{fm},\\
  \tcut&\in\{0.16,0.20,0.24\}~\mathrm{fm},\\
  \tsmax&=1.25~\mathrm{fm}.
\end{aligned}
\end{equation*}
For the isovector charge $\gS{u-d}$, we fix $\tcut$ and vary only $\tslow$, giving three windows:
\begin{equation*}
\begin{aligned}
  \tslow&\in\{0.8,0.9,1.0\}~\mathrm{fm},\\
  \tcut&=0.16~\mathrm{fm},\\
  \tsmax&=1.30~\mathrm{fm}.
\end{aligned}
\end{equation*}
We fix  $\tcut=0.16$~fm, which is the smallest value for which the two-state fit of Eq.~(\ref{eq:fit}) describes the isovector data and resolves its energy gap. We find for the energy gap  $\dEthreej^{u-d}\approx1$~GeV for every ensemble and $\dEthree^{u-d}=0.7$--$0.9$~GeV in the continuum, which is approximately consistent with  the expected  $N\pi\eta$ state coupling to the current that is  about $685$~MeV larger than the nucleon mass. The variation with $\tcut$ is given in Appendix~\ref{app:windows}.   The maximum value of $t_s$ is taken the same as  that of the isoscalar channel. like for the isoscalar, using  larger values  e.g. up to $1.42$~fm yields  a consistent value in the continuum limit. 

For the charm charge $\gS{c}$, we use two values of $tcut$  over a fixed range of separations, giving two windows:
\begin{equation*}
\begin{aligned}
  1.36~\mathrm{fm}&\le t_s\le1.54~\mathrm{fm},\\
  \tcut&\in\{0.50,0.55\}~\mathrm{fm}.
\end{aligned}
\end{equation*}

\begin{figure*}[htbp!]
  \includegraphics[width=\textwidth]{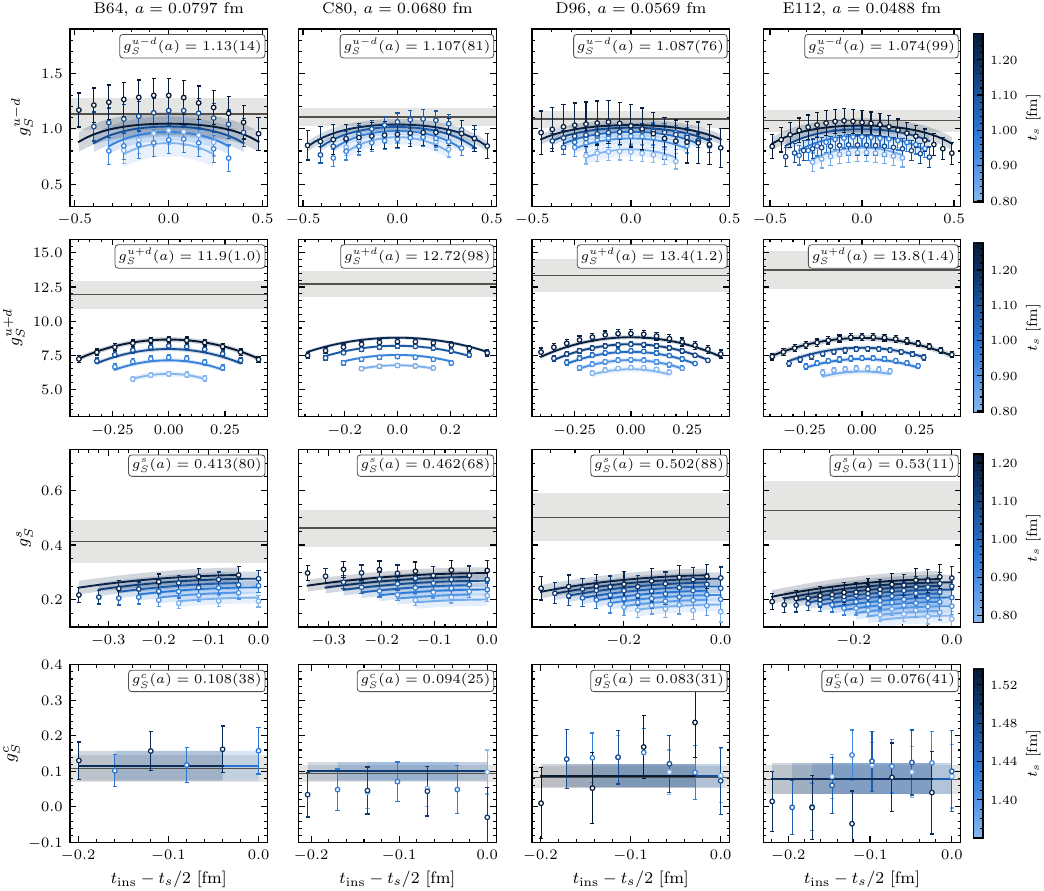}
  \caption{Results of the one-step approach on the renormalized charges. We show fits to the ratios of Eq.~(\ref{eq:ratio}) versus $\tins-t_s/2$. From top to bottom we show the  isovector, isoscalar, strange and charm charges for the  B64, C80, D96 and E112 ensemble from left to right. The curves and bands are the fits at $\tslow=0.8$~fm with $\tcut=0.16$~fm for the isovector and $0.24$~fm for the isoscalar and strange currents, and at $1.36\le t_s\le1.54$~fm with $\tcut=0.50$~fm for the charm ratios. The gray bands give $\gS{}(a_j)=\gS{}+b\,a_j^2$ at the lattice spacing of that ensemble, averaged over the fit windows. For the charm ratio we use plateau fits for all ensembles, with the continuum fit linear in $a^2$ like the other charges. The isovector results for the B64 ensemble are noisier because its connected three-point functions have fewer source positions at $t_s\lesssim1.1$~fm, see Table~\ref{tbl:Stats}. Within errors the two halves of each separation agree: at the window shown, the correlated $\chi^2$ of their difference, with the covariance used in the fit, gives $p=0.21$--$0.68$ on the four ensembles.} 
  \label{fig:ratios}
\end{figure*}

In all cases, the fitting windows are chosen such that the fits resolve the energy gap $\dEthree$, which for the isovector current restricts the insertion cut to $0.16$~fm, as discussed above. We label the windows of each charge listed above by $r=1,\dots,R$, with $R=6$ for $\gS{u+d}$ and $\gS{s}$, $R=3$ for $\gS{u-d}$ and $R=2$ for $\gS{c}$. With the $R$ windows weighted equally, the central value is the mean over the windows, i.e. $\bar g=\frac1R\sum_rg_r$, the statistical error is $\big(\frac1R\sum_r\delta g_r^2\big)^{1/2}$ giving an upper bound since the windows are correlated, and the systematic error $\big(\frac1R\sum_r(g_r-\bar g)^2\big)^{1/2}$ is the variation over the windows. %
Each choice of a fit window results in a continuum value, and we  use  linear in $a^2$ terms for the physical parameters or omitting them. Appendix~\ref{app:baic} compares the results obtain with this procedure with those obtained when we take the model  average over the various fit windows using  the information criterion BAIC~\cite{Jay:2020jkz,Neil:2022joj}. Figure~\ref{fig:ratios} shows results from using a given fit window in a global fit together with the data for the corresponding ratios. As can be seen, the global fit describes the data well. We find that even at the largest value of $t_s$  the  isoscalar and strange ratios lie about $30$--$45\%$ below  the asymptotic value $\gS{}(a_j)$, which demonstrates the large  size of the excited-state contribution, which is  removed by fitting to two-states. The charm ratio on the other hand is flat showing no excited state behavior within the statistical errors. Similar behavior is observed for the different fit windows considered  with $\chi^2/{\rm dof}$ ranging between $0.75$ and $1.2$ and $p$-values between $0.08$ and $0.95$. 
For more details on these fits see Appendix~\ref{app:windows}.

\section{Renormalization}
\label{sec:renormalization}

The matrix elements of the scalar current $S$ are renormalized nonperturbatively in the RI$'$-MOM scheme~\cite{Martinelli:1994ty}, followed by perturbative conversion to the $\overline{\rm MS}$ scheme at the reference scale $\bar{\mu}=2$ GeV. We determine the renormalization factors $Z_P^{ns}$ and $Z_P^{s}$ of the flavor-nonsinglet and flavor-singlet pseudoscalar operator $P$ in the twisted basis, which renormalize the physical isoscalar and isovector scalar currents, respectively [Eq.~(\ref{eq:twist})]. Building upon the calculation of Ref.~\cite{Alexandrou:2024ozj}, we extend the analysis to the E112 ensemble with the smallest lattice  spacing and further improve the methodology following Refs.~\cite{Alexandrou:2026ait,Christos_new_paper}. A comprehensive analysis of the nonsinglet factor based on five lattice spacings is presented in Ref.~\cite{Alexandrou:2026rll}. Here we describe the singlet analysis and report the nonsinglet factor obtained in this work.

The RI$'$-MOM scheme is defined on amputated vertex functions of the pseudoscalar operator in the twisted basis with external offshell quark states in Landau gauge,
\begin{equation}
    \Lambda^{ns (s)}_{P} (p) = \frac{a^{12}}{V} \sum_{x,y,z} e^{-i p (x-y)} \langle q (x) \, P^{ns (s)} (z) \, \bar{q} (y) \rangle_{\rm amp.}. 
\end{equation}
Following continuum perturbation theory~\cite{Gracey:2003yr}, we project onto the ``tree-level'' structure of $\Lambda^{ns (s)}_{P}$ and impose the following conditions to extract the corresponding renormalization factors,
\begin{equation}
	(Z_P^{ns (s)})^{{\rm RI}'} {(Z_q^{{\rm RI}'})}^{-1}  \mathcal{V}_P^{ns (s)} \Bigg |_{p^2 = \mu_0^2} = 1, \label{condition}
\end{equation}
where
\begin{equation}
    \mathcal{V}_P^{ns (s)} = \frac{1}{12} {\rm Tr} \left[\Lambda^{ns (s)}_{P} \gamma_5 \right],
\end{equation}
$\mu_0$ denotes the RI$'$-MOM scale, and $Z_q^{{\rm RI}'}$ is the renormalization factor of the quark field defined by~\cite{ExtendedTwistedMass:2021gbo}
\begin{equation}
     Z_q^{{\rm RI}'} = \frac{1}{12} \sum_{\mu} {\rm Tr} \left[S^{-1} (p) \cdot \frac{-i \ \gamma_\mu}{4 {\tilde{p}}_\mu}\right] \Big|_{p^2 = \mu_0^2}, 
\end{equation}
where $S(p)$ is the quark propagator in the momentum space, and $\tilde{p}_\mu \equiv \sin(a p_\mu) \neq 0$.  
 
The vertex function $\Lambda^{ns (s)}_{P} (p)$ and quark propagator $S(p)$ are calculated using momentum sources~\cite{Gockeler:1998ye} with 10-30 configurations. The singlet vertex function $\Lambda^{s}_{P}$ has an additional disconnected contribution, which is calculated using the stochastic methods described in Sec.~\ref{sec:lattice}.

We employ gauge ensembles specifically generated for our renormalization program, using $N_f=4$ mass-degenerate, clover-improved twisted-mass fermions, whose parameters are given in Refs.~\cite{Alexandrou:2024ozj,Christos_new_paper}. These ensembles cover the same four lattice spacings as the $N_f=2+1+1$ physical-point ensembles used in the calculation of the matrix elements. At each lattice spacing, we consider four ensembles with different values of the twisted-mass parameter $\mu_{\rm sea}$, enabling an extrapolation to the chiral limit. 

\begin{figure*}[htbp!]
\centering
\includegraphics[width=0.49\textwidth]{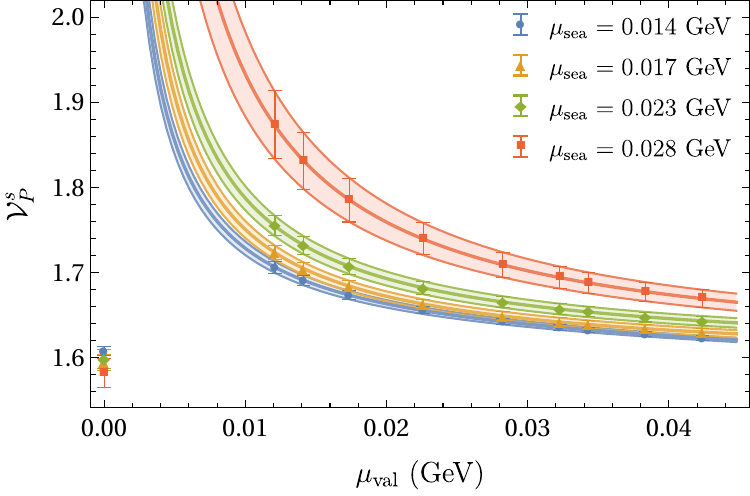} \,
\includegraphics[width=0.49\textwidth]{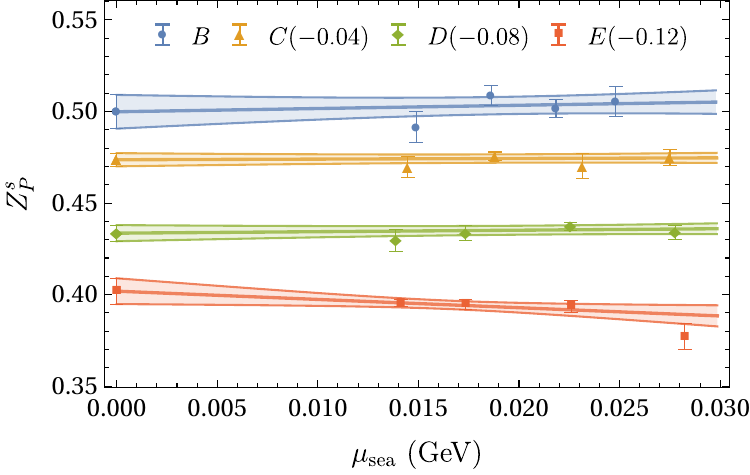}
    \caption{Left: Chiral fit of the pseudoscalar vertex function $\mathcal{V}_P^s$ at the scale ${\mu_0}^2 \simeq 21$ GeV$^2$, as a function of $\mu_{\rm val}$. Blue circles, yellow triangles, green diamonds and red squares show results for different values of $\mu_{\rm sea}$ at the finest E gauge ensemble. The fit of Eq.~\eqref{chiralfitmuval} is employed and the extrapolated $c_0$ values are given at $\mu_{\rm val} = 0$. Right: Chiral fit of the renormalization factor $Z_{P}^{s}$ in the RI$'$-MOM scheme at the scale ${\mu_0}^2 \simeq 21$ GeV$^2$, as a function of $\mu_{\rm sea}$. Blue circles, yellow triangles, green diamonds and red squares show, respectively, results for the B, C, D and E gauge ensembles, accompanied by the same-colored band showing the AIC-average value using constant and linear fits in $\mu_{\rm sea}$. For better visibility, a vertical shift is applied to the data of C, D, and E ensembles by $-0.04$, $-0.08$, and $-0.12$, respectively. The extrapolated values in the chiral $\mu_{\rm sea}$ limit are given at $\mu_{\rm sea} = 0$.}
    \label{fig:chiral_extr}
\end{figure*}

The pseudoscalar vertex function suffers from a pion pole and a dedicated analysis is needed to remove it reliably. We follow the procedure described in Ref.~\cite{ExtendedTwistedMass:2021gbo}, where a non-unitary prescription is employed, in which the values of sea and valence quark masses are not equal. The vertex functions are calculated for multiple values of the valence quark mass for each sea quark mass and a double chiral extrapolation is performed. In particular, for the valence sector, the chiral fit is employed in the projected vertex functions $\mathcal{V}_P$ and has the form:
\begin{align}
    \mathcal{V}_P (\mu_0,\mu_{\rm sea},\mu_{\rm val}) =& \frac{c_{-1}(\mu_0,\mu_{\rm sea})}{\mu_{\rm val}} + c_0 (\mu_0,\mu_{\rm sea}) \nonumber \\
    & + c_1(\mu_0,\mu_{\rm sea}) \cdot \mu_{\rm val}, \label{chiralfitmuval}
\end{align}
where the term proportional to $1/\mu_{\rm val}$ is added to remove the pion pole. The extrapolated values $c_0 (\mu_0,\mu_{\rm sea})$ are used in the condition of Eq.~\eqref{condition} to extract $Z_P^{ns (s)}$ for each $\mu_{\rm sea}$ and $\mu_0$. We then employ a second chiral fit in the sea sector. We perform both constant and linear fits in $\mu_{\rm sea}$ and combine the results through model averaging based on AIC~\cite{Jay:2020jkz}. Representative plots of the two chiral fits are presented in Fig.~\ref{fig:chiral_extr} at $\mu_0^2 \simeq 21$ GeV$^2$, for the singlet renormalization factor. 

To suppress rotational $O(4)$ breaking lattice effects, we employ spatially isotropic momenta satisfying the ``democratic'' criterion: $\sum_{\mu} p_\mu^4/(\sum_\mu p_\mu^2)^2 < 0.3$. In addition, we improve the nonperturbative results by subtracting one-loop discretization effects from both $Z_q$ and $\Lambda^{ns (s)}_{P}$, computed in lattice perturbation theory to all orders in the lattice spacing (see, e.g., ~\cite{Alexandrou:2015sea}).

After chiral extrapolation and artifact subtraction, the resulting renormalization factors are evolved from $\mu_0$ to a large reference scale $\mu_{\rm ref} = \sqrt{21}$ GeV using continuum perturbation theory~\cite{Chetyrkin:1997dh,Gracey:2003yr,Gracey:2022vqr,Constantinou:2016ieh}, as described in Ref.~\cite{Alexandrou:2024ozj}. Residual lattice artifacts depending on the renormalization scale $\mu_0$ are removed through polynomial fits in $a^2 \mu_0^2$. Unlike in Ref.~\cite{Alexandrou:2024ozj}, we perform a joint fit in $a^2\mu_0^2$ using all four lattice spacings, rather than fitting each ensemble separately. We consider the following fit ansatz, 
$$f (a^2 \mu_0^2) = c_0 (a) + c_1 (a^2 \mu_0^2) \times \frac{R_P^{{\rm RI}'} (\alpha_s (\mu^2_{\rm ref}))}{R_P^{{\rm RI}'} (\alpha_s (\mu_0^2))},$$ where $R_P^{{\rm RI}'} (\alpha_s (\mu^2))$ is the evolution function defined in Ref.~\cite{Alexandrou:2024ozj}. These simultaneous fits provide an improved description of the data.

\begin{figure}[htbp!]
\centering
\includegraphics[width=\columnwidth]{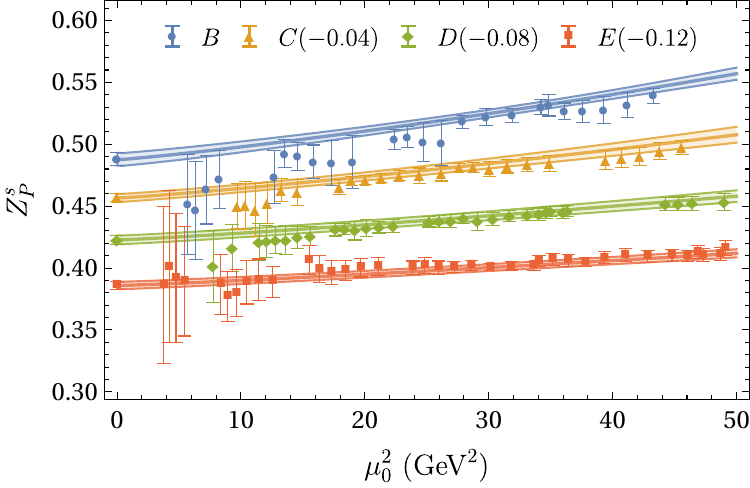}
    \caption{Results for the renormalization factor $Z^{s}_{P}$ in the RI$'$-MOM scheme at the scale $\mu_{\rm ref} = \sqrt{21}$ GeV, as a function of $\mu_0^2$. Symbols, bands and vertical shifts of the B, C, D and E gauge ensembles as in Fig.~\ref{fig:chiral_extr} (right). Polynomial fits in $a^2 \mu_0^2$ are employed in the data for several fit ranges as described in the text. The extrapolated values for each lattice spacing are given at $\mu_0^2 = 0$.}
    \label{fig:Zfactors}
\end{figure}

We employ several fit ranges within $18 \leq \mu_0^2 \leq 46$ GeV$^2$ for both singlet and nonsinglet renormalization factors. Lower momenta are excluded from the analysis, as they suffer from significant hadronic contamination and the perturbative evolution is not reliable in this low-momentum region. The extrapolated values at $\mu_0 = 0$ from all fits are combined using model averaging based on  AIC.  Fig.~\ref{fig:Zfactors} displays the extrapolation to $\mu_0 \rightarrow 0$ for the singlet renormalization factor $Z_P^{s}$.

The extrapolated values at $\mu_0^2 = 0$ are converted to the $\overline{\rm MS}$ scheme at the reference scale $\bar{\mu} = 2$ GeV, using an intermediate Renormalization Group Invariant (RGI) scheme (see Ref.~\cite{Alexandrou:2024ozj}). The final values for both singlet and nonsinglet renormalization factors in the $\overline{\rm MS}$ scheme at 2 GeV and for each lattice-spacing, are reported in Table~\ref{tab:Zfactors}.
\begin{table}
\begin{center}
 \caption{Renormalization factors in the $\overline{\rm MS}$ scheme at 2 GeV for the nonsinglet (second row) and singlet (third row) pseudoscalar operators in the twisted basis used for the   B64, C80, D96 and E112 ensembles. The numbers in parentheses are the total errors, obtained by adding the statistical and systematic uncertainties in quadrature. The systematic uncertainty is determined from the AIC procedure.}
 \renewcommand{\arraystretch}{1.15}
  \begin{tabular}{lllll}
  \hline
  \hline
\ & \qquad B64 & \qquad C80 & \qquad D96 & \qquad E112 \\
\hline
\ $Z^{ns}_{P}$ & \ 0.4701(36) \ & \ 0.4759(21) \ & \ 0.4852(15) \ & \ 0.4882(14) \\
\ $Z^{s}_{P}$ & \ 0.4712(48) \ & \ 0.4803(34)\ & \ 0.4861(37) \ & \ 0.4891(34) \\
\hline
\hline
  \end{tabular}
  \label{tab:Zfactors}
  \end{center}
\end{table}

The renormalized charges on each ensemble are $\gS{q}(a)=Z_P(a)R_q$, with $Z_P^{s}$ for the isovector and $Z_P^{ns}$ for the other currents (Sec.~\ref{sec:corr}). The same factors turn the bare quark masses into the renormalized masses $m_q^R=\mu_q/Z_P^{ns}$ in the $\MSbar$ scheme at $2$~GeV, listed in Table~\ref{tab:masses}. The light and strange masses are the same on all ensembles within $1\%$, as expected for ensembles tuned to the same physical point, and agree with the ETMC determination of Ref.~\cite{ExtendedTwistedMass:2021gbo}. The charm mass decreases by $4\%$ from the coarsest to the finest ensemble, a cutoff effect of order $(am_c)^2$ that the $a^2$ extrapolation of $\gS{c}$ removes.

\begin{table}[!htp]
\caption{Bare quark masses $a\mu_q$, the light twisted mass and the Osterwalder--Seiler valence masses of the strange and charm quarks tuned from the meson sector~\cite{ExtendedTwistedMass:2024nyi,ExtendedTwistedMass:2026hvp}, and the renormalized masses $m_q^R=\mu_q/Z_P^{ns}$ in the $\MSbar$ scheme at $2$~GeV in MeV implied by them, with the error of $Z_P^{ns}$.}
\label{tab:masses}
\footnotesize\setlength{\tabcolsep}{2pt}
\begin{ruledtabular}
\begin{tabular}{lcccccc}
Ensemble & $a\mu_\ell$ & $a\mu_s$ & $a\mu_c$ & $m_\ell^R$ & $m_s^R$ & $m_c^R$ \\
\hline
B64  & 0.0006683 & 0.018338 & 0.23219 & 3.52(3) & 96.6(7) & 1223(9) \\
C80  & 0.0005834 & 0.016006 & 0.19735 & 3.56(2) & 97.6(4) & 1203(5) \\
D96  & 0.0004955 & 0.013594 & 0.16467 & 3.54(1) & 97.2(3) & 1177(4) \\
E112 & 0.0004282 & 0.011752 & 0.14128 & 3.55(1) & 97.3(3) & 1170(3) \\
\end{tabular}
\end{ruledtabular}
\end{table}

\section{Stability analysis}
\label{sec:tests}

We consider the    one-step procedure of Sec.~\ref{sec:global} as our preferred analysis  and the two-step procedure of Sec.~\ref{sec:twostep} as a cross-check. For both we use the same reference fits. Namely, the effective mass and ratios for  the isovector, isoscalar and strange  are fitted with two states and we take  $\dEthree$ as a fit parameter. For the charm ratio we use one-state  (plateau) fits.  The continuum limit is taken by including linear in $a^2$ terms for the energies and charges, also for $\gS{c}$, whose plateau fit has no gap. We note that the window averages are approximately Gaussian, which supports the use of symmetric errors, see Appendix~\ref{app:windows}.

Within the one-step procedure, we verify the stability of the results by fixing the energy gap to the threshold instead of fitting it, by omitting the cutoff effects in the continuum limit, and by excluding the coarsest ensemble. For the charm charge we also omit the term linear in $a^2$. We keep the same data and fit ranges. We also consider different fits by modifying $\dEthree$. In the following, we discuss the different fits performed.

\textit{Excited states.}--- We fix $\dEthree$ to the threshold non-interacting energy gap $\Delta E_{{\rm th},j}$ of the lowest multihadron level that each current couples. Namely, we take $\dEthree=2m_\pi$ ($N\pi\pi$) for the isoscalar and strange currents and $\dEthree=m_\pi+m_\eta$ ($N\pi\eta$) for the isovector current. We fit with
fixed energy gap in Eq.~(\ref{eq:fit}) with $\dEthreej=\Delta E_{{\rm th},j}$ for each ensemble.
Everything else is kept the same as in  the reference one-step procedure: namely, the denominator, the two-state fit of the effective energy, the amplitudes $A_j$ and $B_j$ ($B_j=0$ for the strange current) and, $g_{S,j}^{q}=\gS{q}(a_j)$ of Eq.~(\ref{eq:global}). Table~\ref{tab:extests} gives the changes in the charges compared to the preferred  reference analysis. 
As can be seen, fixing $\dEthree$ to  the $N\pi\pi$ threshold increases the mean value of $\gS{u+d}$ and $\gS{s}$. However, it worsens the quality of the fits, by $\Delta\chi^2=11$--$27$ for $\gS{u+d}$. The worsening of the fit does not contradict our finding that in the continuum limit the energy gap $\dEthree^{u+d}=313(70)(20)$~MeV is compatible with the threshold energy. For the isovector charge fixing $\dEthree$ at the threshold $N\pi\eta$ also yields a consistent  result for  $\gS{u-}$.

In the \textit{two-step procedure} we fit each ensemble on its own with the fixed gap, take the fits through the same continuum limit and compare with the two-step results of Table~\ref{tab:charges}. The fixed gap raises the continuum values of $\gS{u+d}$ by $19\%$, of $\gS{s}$ by $22\%$ and of $\gS{u-d}$ by $10\%$, by at most $1.1$ times the statistical error of the two-step results. In both procedures the fixed gap thus raises the isoscalar charges by up to about one statistical error, although the data disfavor it.

\begin{table}[!htp]
\caption{Excited-state test: relative change of the charges from the reference fit, Eq.~(\ref{eq:fit}) with the gap $\dEthree$ free, when the gap is fixed to the threshold $\Delta E_{\rm th}$, $m_\pi+m_\eta$ ($N\pi\eta$) for $\gS{u-d}$ and $2m_\pi$ ($N\pi\pi$) for $\gS{u+d}$ and $\gS{s}$. One-step procedure: change of the equal-weight window average, with the range of the shifts per window in units of the standard deviation of the difference. Two-step procedure: change of the continuum value linear in $a^2$ relative to the two-step result of Table~\ref{tab:charges}, with the shift in units of its statistical error.}
\label{tab:extests}
\small
\begin{ruledtabular}
\begin{tabular}{lc ccc}
model & $\dEthree$ & $\Delta\gS{u-d}$ & $\Delta\gS{u+d}$ & $\Delta\gS{s}$ \\
\hline
reference & free & & & \\
\hline
\multicolumn{5}{l}{one-step procedure} \\
fixed gap & $\Delta E_{\rm th}$ & $+4\%$ & $+16\%$ & $+21\%$ \\
\quad shift [$\sigma$] & & 0.1--0.8 & 0.8--2.4 & 0.4--1.2 \\
\hline
\multicolumn{5}{l}{two-step procedure} \\
fixed gap & $\Delta E_{\rm th}$ & $+10\%$ & $+19\%$ & $+22\%$ \\
\quad shift [$\sigma_{\rm stat}$] & & 0.4 & 1.1 & 0.7 \\
\end{tabular}
\end{ruledtabular}
\end{table}

\textit{Continuum extrapolation.}---Omitting cutoff effects in the one-step procedure changes the charges by $+5\%$ ($\gS{u-d}$), $-12\%$ ($\gS{u+d}$), $-20\%$ ($\gS{s}$) and $+63\%$ ($\gS{c}$, from $0.057(75)$ to $0.093(24)$), yielding consistent results within  errors, see Table~\ref{tab:charges}. If we exclude the coarsest B64 ensemble from the global fit gives $\gS{u-d}=1.25(39)(7)$, $\gS{u+d}=16.8(3.3)(0.7)$ and $\gS{s}=0.43(45)(15)$, compatible with the results when including all four ensembles but with larger errors. Using the  two-step procedure also gives compatible results between including $a^2$-terms and omitting them.

\section{Systematic uncertainties}
\label{sec:syst}

The second error of the quoted charges is the systematic uncertainty. We discuss here how it is determined and which effects are neglected.

\textit{Fit windows.}---The choice of the fit window is the dominant systematic effect that we quantify. In the one-step procedure each of the $R$ windows of Sec.~\ref{sec:global} gives a continuum value, and their spread around the mean is the window error given with the one-step results in Table~\ref{tab:charges}. These windows are nested fits to the same data, so that their spread alone can underestimate the sensitivity to the window. For $\gS{c}$, with two windows that differ by one cut, it is only $0.0007$. In the two-step procedure every combination of the fit windows of the four ensembles is extrapolated to the continuum on its own, and the spread over the combinations samples more windows. As the systematic error of the final results we take the larger of the two spreads for each charge, $0.03$ for $\gS{u-d}$ from the one-step procedure and $0.7$, $0.03$ and $0.021$ for $\gS{u+d}$, $\gS{s}$ and $\gS{c}$ from the two-step procedure. The variations of Sec.~\ref{sec:tests} are checks of the preferred analysis and are not added to the error.

\textit{Cutoff effects of $\gS{c}$.}---The data do not resolve the $a^2$ dependence of $\gS{c}$: the slope is $b=8(16)(1)$~fm$^{-2}$. We nevertheless keep the term linear in $a^2$, as for the other charges, so that the uncertainty of the continuum extrapolation is contained in the statistical error. Omitting the term gives $\gS{c}=0.093(24)(5)$, within the error of the quoted result.

\textit{Renormalization and scale setting.}---The uncertainties of the renormalization factors, below $1\%$, and of the lattice spacings, which change the results by less than $0.2\%$, are negligible compared with the statistical errors.

\textit{Finite volume.}---Finite-volume effects on the nucleon matrix elements are exponentially suppressed in $m_\pi L$. For $\sigma_{\pi N}$, next-to-next-to-leading-order chiral perturbation theory~\cite{Beane:2004tw,Gupta:2021ahb} gives a shift in a box of size $L$,
\begin{align}
  \Delta\sigma_{\pi N}(L)={}&-\frac{3g_A^2m_\pi^3}{64\pi F^2}\sum_{\vec n\neq0}e^{-|\vec n|m_\pi L}\Big(1-\frac{2}{|\vec n|m_\pi L}\Big)\nonumber\\
  &-\frac{3m_\pi^4}{8\pi^2F^2}\sum_{\vec n\neq0}\Big[(2c_1-c_3)\,K_0(|\vec n|m_\pi L)\nonumber\\
  &\qquad+(c_2+2c_3-4c_1)\frac{K_1(|\vec n|m_\pi L)}{|\vec n|m_\pi L}\Big],
  \label{eq:fv}
\end{align}
with $\vec n\in\mathbb Z^3$ and $K_\nu$ the modified Bessel functions. The first term is of ${\cal O}(p^3)$~\cite{Beane:2004tw}, the second of ${\cal O}(p^4)$ with the low-energy constants $c_1=-1.11$, $c_2=3.13$ and $c_3=-5.61$~GeV$^{-1}$ of Ref.~\cite{Hoferichter:2015hva}, and we use $g_A=1.276$ and $F=92.3$~MeV. With the pion mass and box size of each ensemble, $m_\pi L=3.6$--$3.9$, Eq.~(\ref{eq:fv}) gives $-1.7$~MeV on B64 and $-1.3$~MeV for the other ensembles~\cite{Alexandrou:2026sigma}, that is $-4\%$ and $-3\%$ of $\gS{u+d}$ for each ensemble. They would change the continuum value of $\gS{u+d}$ by about $2\%$, well within our statistical errors. In addition, one does not know the accuracy of the chiral perturbation expansion. Given the smallness of the effect and the uncertainties of the chiral perturbation result, we neglect  finite volume effects.

\section{Results}
\label{sec:results}
\begin{figure}[htbp!]
  \includegraphics[width=\columnwidth]{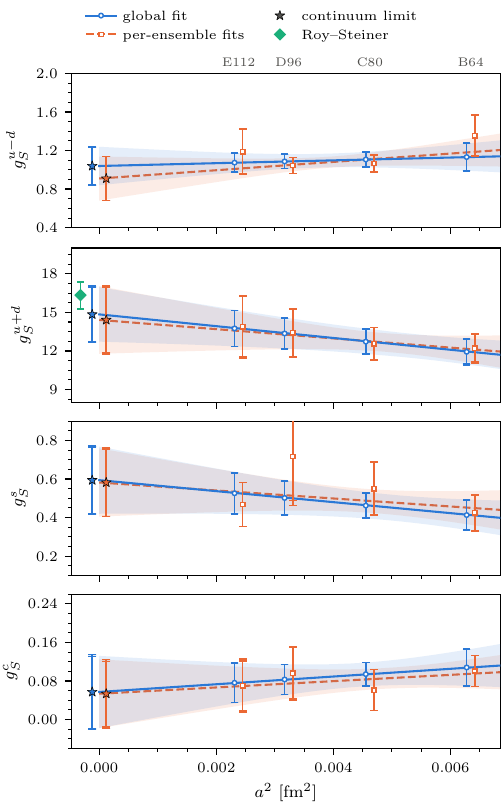}\\
  \vspace*{-0.3cm}
  \caption{Continuum extrapolation of the renormalized scalar charges $\gS{u-d}$, $\gS{u+d}$, $\gS{s}$ and $\gS{c}$ (top to bottom) in the $\MSbar$ scheme at $2$~GeV with the one- and two-step procedures of Sec.~\ref{sec:analysis}, both linear in $a^2$ for all four charges. Circles: the one-step result at the lattice spacing of each ensemble, $\gS{}+b\,a_j^2$, averaged over the fit windows. Solid lines and bands: its continuum extrapolation. Squares: the fits of each ensemble on its own, averaged over its fit windows. These averages are shown for display only, since the two-step continuum limit is taken for every combination of windows and averaged afterwards. Dashed lines and bands: the two-step continuum extrapolation. Stars: the continuum value of each procedure. For every point the inner error bar is the statistical error and the outer one the statistical and systematic errors added in quadrature. Diamond: the Roy--Steiner value of $\sigma_{\pi N}$ converted to isospin-symmetric QCD~\cite{Hoferichter:2015dsa,Hoferichter:2023ptl} and divided by the FLAG light-quark mass.}
  \vspace*{-0.4cm}
  \label{fig:charges}
\end{figure}

We check that
the one- and two-step procedures give consistent  continuum values for the  charges. In Table~\ref{tab:charges} and Fig.~\ref{fig:charges} we show the results from the one-step preferred analysis as well as from the two-step procedure treating cutoff effects similarly. As can be seen the results are in agreement. In the global fits, the slopes $b$ and $b_E$, averaged over the fit windows, are compatible with zero within $1.3$ standard deviations, the largest being the slope $b$ for $\gS{u+d}$. Thus, neglecting cutoff effects, yield compatible results  with when using  linear in $a^2$-terms.  As explained, our final values are for our preferred reference analysis, which includes the linear in $a^2$-terms for all four charges.  

\begin{table*}[!htp]
\caption{Renormalized scalar charges in the $\MSbar$ scheme at $2$~GeV using the one- and two-step procedures.  Top panel: fits of each ensemble  averaged over the fit ranges  with the statistical and systematic errors added in quadrature. We include the continuum extrapolated results with linear in $a^2$-terms and omitting them. For the isovector ratio, whose cut is fixed at $\tcut\approx0.16$~fm, the windows of the two-step procedure are the chosen $\tslow$ and the next larger separation on each ensemble, and the systematic error is the spread over their $16$ combinations. Bottom panel: Results from the one-step procedure when including linear in $a^2$-terms or omitting them. We give both  statistical error and systematic errors due to the variation of the fit  ranges. For each ensemble, we  give  $\gS{}+b\,a^2$ for the isovector, isoscalar and strange   and for $\gS{c}$. The rows $b$ and $b_E$ give the slopes of $\gS{}(a)=\gS{}+b\,a^2$ and $\dEthree(a)=\dEthree+b_E\,a^2$ of the fits linear in $a^2$, averaged over the fit ranges  }%
\label{tab:charges}
\begin{ruledtabular}
\renewcommand{\arraystretch}{1.2}
\begin{tabular}{lcccc}
 & $\gS{u-d}$ & $\gS{u+d}$ & $\gS{s}$ & $\gS{c}$ \\
\hline
\multicolumn{5}{l}{Two-step procedure} \\
B64 & 1.35(21) & 12.2(1.1) & 0.424(94) & 0.101(32) \\
C80 & 1.065(88) & 12.6(1.3) & 0.55(14) & 0.061(43) \\
D96 & 1.044(84) & 13.4(1.9) & 0.72(25) & 0.096(55) \\
E112 & 1.19(23) & 13.9(2.4) & 0.47(11) & 0.070(55) \\
\hline
$a\to0$, linear in $a^2$ & 0.91(23)(3) & 14.41(2.54)(0.69) & 0.582(174)(35) & 0.054(68)(21) \\
$b$ [fm$^{-2}$] & 43(55)(10) & $-359(497)(150)$ & $-20.7(35.6)(6.5)$ & 6.5(13.5)(3.7) \\
$a\to0$, constant & 1.082(54)(13) & 12.64(69)(18) & 0.487(60)(13) & 0.0845(209)(46) \\
\hline
\multicolumn{5}{l}{One-step procedure} \\
$a\to0$, linear in $a^2$ & 1.040(197)(33) & 14.84(2.08)(0.41) & 0.594(173)(22) & 0.057(75)(1) \\
$b$ [fm$^{-2}$] & 15(48)(11) & $-458(339)(107)$ & $-28.5(31.9)(4.5)$ & 8.0(15.7)(1.1) \\
$a\to0$, constant & 1.088(69)(8) & 13.03(1.22)(0.15) & 0.475(67)(22) & 0.0934(238)(45) \\
$\dEthree$ [MeV] & 852(362)(90) & 313(70)(20) & 311(178)(35) & -- \\
$b_E$ [GeV\,fm$^{-2}$] & 29(83)(14) & 20.6(16.7)(5.9) & 26(42)(11) & -- \\
\end{tabular}
\end{ruledtabular}
\end{table*}

\begin{figure}[htbp!]
  \includegraphics[width=\columnwidth]{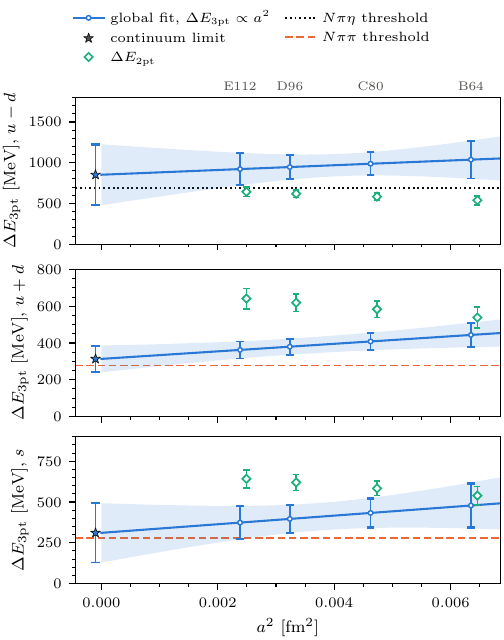}\\
  \vspace*{-0.3cm}
  \caption{Continuum extrapolation of $\dEthree$ for the isovector,  isoscalar and strange currents (top to bottom), from the one-step procedure. Circles: the one-step result at the lattice spacing of each ensemble, $\dEthree+b_E\,a_j^2$, averaged over the fit windows like the continuum value. Solid lines and bands: $\dEthree(a)=\dEthree+b_E\,a^2$ averaged over the fit windows. Stars: the continuum value of $\dEthree$. For the circles and stars the inner error bar is the statistical error and the outer one the statistical and systematic errors added in quadrature, as in Fig.~\ref{fig:charges}. Diamonds: $\dEtwo$ from the one-step fit to the effective mass. Dashed lines in the middle and bottom panels: the noninteracting $N\pi\pi$ threshold energy gap  of $2m_\pi$. Dotted line in the top panel: the non-interacting $N\pi\eta$ threshold energy gap of $m_\pi+m_\eta$~\cite{ParticleDataGroup:2026mpi}.}
  \vspace*{-0.4cm}
  \label{fig:gaps}
\end{figure}

Figure~\ref{fig:gaps} shows results on $\dEthree$ determined in the one-step procedure. The continuum values $\dEthree^{u+d}=313(70)(20)$~MeV and $\dEthree^{s}=311(178)(35)$~MeV are compatible with the $N\pi\pi$ threshold energy   
 gap. In our variational analysis of the B64 ensemble, including a nucleon--$\sigma$ interpolator substantially reduced the time dependence of the isoscalar ratio~\cite{Alexandrou:2026kwz}, which points to an $s$-wave $N\pi\pi$ state  coupling strongly to the isoscalar current in the three-point function, but weakly to the nucleon interpolator in the two-point function. The isovector energy gap, $\dEthree^{u-d}=852(362)(90)$~MeV in the continuum  lies well above the $N\pi\pi$ threshold, consistent with the negative $G$ parity of the isovector current, which forbids its direct coupling to a pion pair. 

In Table~\ref{tab:charges}, we give values of the charges in the $\MSbar$ scheme at $2$~GeV, using the one- and two-step procedures with our preferred analysis of excited states and continuum extrapolation. We include the error of the renormalization factors  added in quadrature. The final values for the charges are  
\begin{align}
  \gS{u-d}&=1.04(20)(3),\qquad \gS{u+d}=14.8(2.1)(0.7),\nonumber\\
  \gS{s}&=0.59(17)(3),\qquad\;\; \gS{c}=0.057(75)(21),
  \label{eq:charges}
\end{align}
where the first error is statistical and the second the systematic from the variation over the fit windows. We note that if instead we multiply the bare matrix element with the corresponding bare mass of each ensemble and performing the preferred analysis we recover the nucleon sigma terms %
$\sigma_{\pi N}$, $\sigma_s$ and $\sigma_c$~\cite{Alexandrou:2026sigma}.
The charges are correlated through the common gauge configurations and effective mass input: including the systematic errors, the correlation is $0.19$ between $\gS{u+d}$ and $\gS{s}$, $0.25$ between $\gS{s}$ and $\gS{c}$, and below $0.1$ for the other pairs.
 With this correlation the strangeness content of the nucleon follows from the charges alone, $y=2\gS{s}/\gS{u+d}=0.080(24)$. The joint covariance of the four charges and the three sigma terms is given in the ancillary file \texttt{covariance.txt}.

In Table~\ref{tab:final}, we give our final values of the charges. Taking  the FLAG averages for the individual light-quark masses, namely $m_u=2.14(8)$~MeV and $m_d=4.70(5)$~MeV in the $\MSbar$ scheme at $2$~GeV for $N_f=2+1+1$~\cite{FlavourLatticeAveragingGroupFLAG:2024oxs}, the charges split the light-quark contribution to the nucleon mass into the following flavor components: $\sigma_u=m_u(\gS{u+d}+\gS{u-d})/2=17.0(2.4)$~MeV and $\sigma_d=m_d(\gS{u+d}-\gS{u-d})/2=32.4(5.2)$~MeV, and give the couplings $f_{T_u}=\sigma_u/m_N=0.018(3)$ and $f_{T_d}=0.035(6)$ that enter isospin-violating dark-matter scenarios. The quark-mass difference $m_d-m_u=2.56(9)$~MeV gives the strong contribution to the neutron--proton mass splitting, $(m_n-m_p)^{\rm QCD}=(m_d-m_u)\gS{u-d}=2.7(5)$~MeV, consistent with the value required by the physical splitting of $1.29$~MeV and an electromagnetic contribution of about $-1$~MeV.

\begin{table}[!htp]
\caption{Final value of the charges in the  $\MSbar$ scheme at $2$~GeV. The first error is statistical and the second systematic. We also give the continuum values of $\dEthree$. For the charm ratio we use a  plateau fit. Derived quantities use the FLAG quark masses as indicated.}
\label{tab:final}
\small
\begin{ruledtabular}
\begin{tabular}{lll}
$\gS{u-d}$ & $1.04(20)(3)$ & \\
$\gS{u+d}$ & $14.8(2.1)(0.7)$ & \\
$\gS{s}$ & $0.59(17)(3)$ & \\
$\gS{c}$ & $0.057(75)(21)$ & \\
$\dEthree^{u-d}$ & $852(362)(90)$~MeV & isovector \\
$\dEthree^{u+d}$ & $313(70)(20)$~MeV & isoscalar \\
$\dEthree^{s}$ & $311(178)(35)$~MeV & strange \\
$y=2\gS{s}/\gS{u+d}$ & $0.080(24)$ & \\
$\sigma_u$, $\sigma_d$ & $17.0(2.4)$, $32.4(5.2)$~MeV & FLAG $m_u$, $m_d$ \\
$f_{T_u}$, $f_{T_d}$ & $0.018(3)$, $0.035(6)$ & FLAG $m_u$, $m_d$ \\
$(m_n-m_p)^{\rm QCD}$ & $2.7(5)$~MeV & FLAG $m_d-m_u$ \\
\end{tabular}
\end{ruledtabular}
\end{table}

\begin{figure*}[htbp!]
  \includegraphics[width=\textwidth]{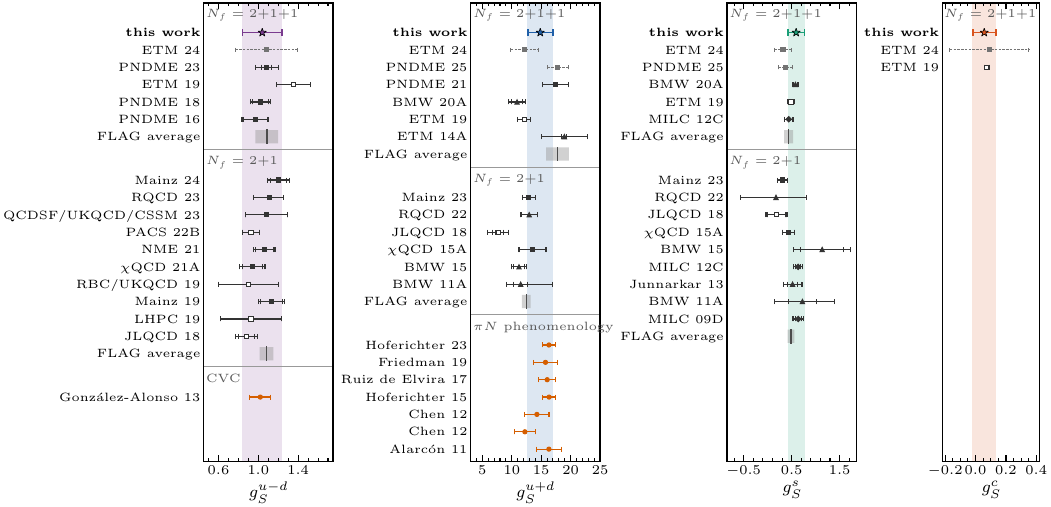}
  \caption{Charges determined in this work (stars and bands) compared with other determinations as compiled in the FLAG 2024 review~\cite{FlavourLatticeAveragingGroupFLAG:2024oxs}, in the $\MSbar$ scheme at $2$~GeV and grouped by the number of flavors. Left: $\gS{u-d}$ from lattice calculations of the matrix element~\cite{Jang:2023zts,Alexandrou:2019brg,Gupta:2018qil,Bhattacharya:2016zcn,Djukanovic:2024krw,Bali:2023sdi,Smail:2023eyk,Tsuji:2022ric,Park:2021ypf,Liu:2021irg,Abramczyk:2019fnf,Harris:2019bih,Hasan:2019noy,Yamanaka:2018uud} and from the conserved vector current (CVC)~\cite{Gonzalez-Alonso:2013ura}. Second and third panels: $\gS{u+d}$ and $\gS{s}$ from the lattice determinations of $\sigma_{\pi N}$ and $\sigma_s$ from direct matrix elements (squares)~\cite{Park:2025rxi,Gupta:2021ahb,Alexandrou:2019brg,Agadjanov:2023efe,Yamanaka:2018uud,Yang:2015uis}, the Feynman--Hellmann method (triangles)~\cite{Borsanyi:2020bpd,Alexandrou:2014sha,RQCD:2022xux,Durr:2015dna,Junnarkar:2013ac,Durr:2011mp} and the hybrid method (diamonds)~\cite{Freeman:2012ry,Toussaint:2009pz}, divided by the FLAG quark masses of the same flavor content (for MILC~12C the quoted $\braket{N|\bar ss|N}$), and from pion--nucleon scattering (circles)~\cite{Hoferichter:2023ptl,RuizdeElvira:2017stg,Hoferichter:2015dsa,Chen:2012nx,Alarcon:2011zs} and pionic atoms (Friedman~19, not in the FLAG 2024 review)~\cite{Friedman:2019zhc}, converted to isospin-symmetric QCD~\cite{Hoferichter:2023ptl}. Right: $\gS{c}$ as quoted by ETM~24~\cite{Alexandrou:2024ozj} and ETM~19~\cite{Alexandrou:2019brg}. Filled symbols: lattice results extrapolated to the continuum limit. Open symbols: lattice results without a continuum limit, following the ratings of the FLAG review. Gray boxes: the FLAG averages. Gray symbols with dashed error bars: results that appeared after the 2024 FLAG review, an earlier ETMC analysis using the B64, C80 and D96 gauge ensembles~\cite{Alexandrou:2024ozj} and PNDME~25~\cite{Park:2025rxi}. For our results and for other lattice results that quote them separately, the inner error bar is the statistical error and the outer one the statistical and systematic errors added in quadrature, as in Fig.~\ref{fig:charges}. For the other results only the total error is shown. The bands give the total error of our results.}
  \label{fig:comparison}
\end{figure*}

\section{Comparison with other results}
\label{sec:comparison}

Fig.~\ref{fig:comparison} compares our values of the charges with the lattice QCD results compiled in the FLAG 2024 review~\cite{FlavourLatticeAveragingGroupFLAG:2024oxs}, with its averages, and with more recent results. For this comparison, we convert the sigma terms given in FLAG 2024  to charges with the FLAG quark masses of the same flavor content, namely we take $m_{ud}=3.427(51)$ and $m_s=93.46(58)$~MeV for $N_f=2+1+1$ and $m_{ud}=3.387(39)$ and $m_s=92.4(1.0)$~MeV for $N_f=2+1$. The phenomenological values of $\sigma_{\pi N}$ are first converted to isospin-symmetric QCD by $-3.1(5)$~MeV~\cite{Hoferichter:2023ptl}. Here we discuss only determinations that include at least one ensemble at the physical pion mass, and we focus on how their approach differs from ours. Our analysis is the only one that takes the continuum limit using only ensembles at the physical pion mass, so that no chiral extrapolation is needed, while leaving the excited-state gap $\dEthree$ as a free fit parameter without priors.

\textit{Isovector charge.}---The isovector scalar current cannot create a pion pair, and its gap lies near $1$~GeV. The treatment of the low-lying multihadron states therefore does not play a big role, and determinations with different excited-state analyses agree:
\begin{itemize}
\item PNDME~23~\cite{Jang:2023zts} uses clover valence quarks and  $N_f=2+1+1$ staggered HISQ sea quark ensembles. They perform a combined chiral and continuum extrapolation, obtaining $\gS{u-d}=1.085(50)(103)$, the only result in the FLAG average for this flavor content.
\item Mainz~24~\cite{Djukanovic:2024krw} and RQCD~23~\cite{Bali:2023sdi} use $N_f=2+1$ clover-improved ensembles with pion masses down to the physical one and perform chiral and continuum extrapolations, obtaining $1.203(77)(81)$ and $1.11\big(^{+14}_{-16}\big)$.
\item Earlier ETMC analyses gave $1.35(17)$ using the B64 ensemble alone~\cite{Alexandrou:2019brg} and $1.08(31)$ from the B64, C80 and D96 ensembles with the gap taken from the two-point function~\cite{Alexandrou:2024ozj}.
\end{itemize}
We find a value of $\gS{u-d}=1.04(20)(3)$ that agrees with all of them, and consequently with the FLAG averages, and also with $1.02(11)$ obtained from the QCD part of the neutron--proton mass splitting and the quark-mass difference through the conserved vector current relation~\cite{Gonzalez-Alonso:2013ura}.

\textit{Isoscalar charge.}---Here, how the  excited-states are treated is decisive. The isoscalar scalar current couples strongly to $N\pi\pi$ states that cannot be extracted from  the two-point function analysis~\cite{Gupta:2021ahb}. Lattice  determinations fall into three groups:
\begin{itemize}
\item \textit{Gap from the two-point function.} The ETMC analysis of Ref.~\cite{Alexandrou:2024ozj} using the B64,C80 and D96 ensembles set $\dEthree=\dEtwo$. Using $\sigma_{\pi N}$ from Ref.~\cite{Alexandrou:2024ozj} we find   $\gS{u+d}=12.2(2.4)$. The analysis by PNDME, with a first excited state fixed from the two-point function, gives $\sigma_{\pi N}=41.9(4.9)$~MeV~\cite{Gupta:2021ahb} and $42(6)$~MeV~\cite{Park:2025rxi}, that is $\gS{u+d}\approx12$. %
\item \textit{Gap constrained by a prior.} PNDME~21~\cite{Gupta:2021ahb} and PNDME~25~\cite{Park:2025rxi} used clover valence quarks on $N_f=2+1+1$ HISQ staggered sea quark ensembles and placed a narrow prior on the first excited-state energy at the noninteracting $N\pi$ and $N\pi\pi$ level, motivated by chiral perturbation theory. This increased the value of $\sigma_{\pi N}$ to $59.6(7.4)$ and $61(6)$~MeV, that corresponds to $\gS{u+d}=17.4(2.2)$ and $17.8(1.8)$. The difference here is that we  impose no priors. We find a fitted energy gap of $\dEthree=313(70)(20)$~MeV in the continuum, which agrees with the   $N\pi\pi$ threshold, and $\gS{u+d}=14.8(2.1)(0.7)$.
\item \textit{Feynman--Hellmann method.} RQCD~22~\cite{RQCD:2022xux} obtains $\sigma_{\pi N}$ from the quark-mass dependence of the nucleon mass, which involves no three-point function and hence no excited-state fit of the matrix element. Its value corresponds to $\gS{u+d}=13.0(1.4)$, $0.7$ standard deviations below ours.
\end{itemize}
The Roy--Steiner analysis of pion--nucleon scattering, $\sigma_{\pi N}=56.0(3.5)$~MeV~\cite{Hoferichter:2015dsa,Hoferichter:2023ptl}, corresponds to $\gS{u+d}=16.3(1.0)$, in agreement with our value.

\textit{Strange charge.}---The analysis of the strange quark ratio  yields an  energy gap $\dEthree=311(178)(35)$, in agreement with the one found for  the isoscalar ratio. This points to the fact that the strange scalar current also couples to the $N\pi\pi$ states. PNDME~25~\cite{Park:2025rxi} instead set $\dEthree=\dEtwo$  and obtains $\gS{s}=0.37(14)$, in agreement with the previous ETMC analysis where we also used $\dEthree=\dEtwo$ obtaining $0.16(37)$~\cite{Alexandrou:2024ozj}. Given the large statistical errors, these values are in agreement with what we find here, namely $\gS{s}=0.59(17)(3)$, which also agrees  with the FLAG average.

\textit{Charm charge.}---The charm ratio shows no excited-state dependence within its errors and is fitted with a constant. The previous ETMC analysis found  a value of  $\gS{c}=0.075(17)$ using the B64 ensemble alone~\cite{Alexandrou:2019brg} and $0.09(26)$ in the continuum limit when using the B64, C80 and D96 ensembles~\cite{Alexandrou:2024ozj}. Both values agree with the value of $\gS{c}=0.057(75)(21)$ of this work. The larger error  is due to the fact that we include a linear in $a^2$ extrapolation instead of just a constant. Dropping the linear extrapolation the values would be  $0.093(24)(5)$, consistent with what obtained when including the linear in $a^2$ extrapolation.

\section{Conclusions and outlook}
\label{sec:conclusions}

We  determine the isovector, isoscalar, strange and charm scalar charges of the nucleon directly at the physical pion mass and in the continuum limit. The calculation uses four $N_f=2+1+1$ twisted-mass ensembles with lattice spacings from $0.080$~fm to $0.049$~fm and similar spatial volumes, includes the connected and disconnected contributions for every ensemble, and renormalizes the currents nonperturbatively. Three features distinguish it from earlier determinations: i) No chiral extrapolation enters, since every ensemble is simulated at the physical pion mass; ii) The continuum limit is done at approximately fixed quark masses and spatial volumes employing the  four lattice spacings, with the term linear in $a^2$ kept for all four charges; ii) The excited-state gap of each three-point function is a free fit parameter and the fits are performed without priors.

We find that energy gap $\dEthree$ determined from the three-point function depends on the flavor quantum numbers of the current. For the isoscalar and strange currents we find that $\dEthree$ in the continuum limit is consistent with  the $N\pi\pi$ threshold and smaller than $\dEtwo$ extracted from the effective mass For the isovector current, which cannot create a pion pair, $\dEthree\approx \dEtwo$.  The multihadron $N\pi\pi$ contamination of the scalar matrix elements, motivated by chiral effective theory and employed in Ref.~\cite{Gupta:2021ahb}, is thus confirmed in our analysis at the physical point, without being imposed in the fitting process.

Our final values of  the light, strange and charm  charges, collected in Table~\ref{tab:final}, are compared with other determinations in Fig.~\ref{fig:comparison}. We find that the  isovector, isoscalar and strange  charges agrees with the FLAG averages with our value for the isoscalar charge  being consistent with the value extracted from by pion--nucleon scattering data. The bigger spread of the lattice data seen for the isoscalar charge is  due to the different treatment of the excited states. The strange charge is nonzero at more than three standard deviations, whereas for the charm charge, the conservative continuum extrapolation produces a non-zero mean value but with an error that makes it compatible with zero. Using the values of  charges determine  the strangeness content of the nucleon without quark-mass input, obtaining $y=0.080(24)$. Combining with the FLAG quark-mass difference, the strong contribution to the neutron--proton mass splitting is  $(m_n-m_p)_{\rm QCD}=2.7(5)$~MeV, consistent with the physical splitting once the electromagnetic contribution of about $-1$~MeV is added.

In future work one can reduce the statistical errors that dominate  the disconnected contributions of the isoscalar, strange and charm charges. In particular, one needs a better treatment of the error that grows with the lattice volume and thus affects the ensembles closer to the continuum limit. Smaller errors on these finer ensembles would provide a better control of the continuum extrapolation and reduce the error. Another improvement would be to use  a variational basis with multihadron interpolators for all four ensembles, as demonstrated on one ensemble in Ref.~\cite{Alexandrou:2026kwz}, which would remove the leading contamination at the level of the correlators and replace the fitted gap by a measured spectrum.  A final analysis when the statistical errors are reduced is to check using   larger  volumes at fixed lattice spacing. 

\appendix

\section{One-end trick for the disconnected loops}
\label{app:oneend}

In the twisted basis the light doublet has the Dirac operators $D_\pm=D_W+m_{\rm cr}\pm i\mu_\ell\gamma_5$ for the up and down quark, where $D_W$ is the Wilson--clover operator and $m_{\rm cr}$ the critical mass. By Eq.~(\ref{eq:twist}) the physical isoscalar current is $\bar\psi\psi=i\bar\chi\gamma_5\tau^3\chi$, and contracting $\bar\chi\Gamma\chi$ to $-{\rm Tr}\,[\Gamma D^{-1}]$, its loop at the insertion time $t$, with $x=(t,\vec x)$, is
\begin{equation}
  L_{u+d}(t)=-i\sum_{\vec x}{\rm Tr}\big[\gamma_5\big(D_+^{-1}-D_-^{-1}\big)(x,x)\big],
  \label{eq:loop_twisted}
\end{equation}
where the trace runs over spin and color. The difference of the two traces is proportional to $\mu_\ell$, as shown below. If each trace is estimated stochastically on its own, the noise from the off-diagonal elements of $D_\pm^{-1}$ is not suppressed by $\mu_\ell$.

The difference of the two propagators follows from $D_--D_+=-2i\mu_\ell\gamma_5$,
\begin{equation}
  D_+^{-1}-D_-^{-1}=D_+^{-1}\big(D_--D_+\big)D_-^{-1}=-2i\mu_\ell\,D_+^{-1}\gamma_5D_-^{-1},
\end{equation}
and $\gamma_5$-hermiticity, $\gamma_5D_+\gamma_5=D_-^\dagger$, gives $D_-^{-1}=\gamma_5(D_+^{-1})^\dagger\gamma_5$, so that
\begin{equation}
  D_+^{-1}-D_-^{-1}=-2i\mu_\ell\,D_+^{-1}\big(D_+^{-1}\big)^\dagger\gamma_5 .
  \label{eq:oneend_identity}
\end{equation}
Inserted in Eq.~(\ref{eq:loop_twisted}), with $\gamma_5^2=1$ under the spin trace,
\begin{equation}
  L_{u+d}(t)=-2\mu_\ell\sum_{\vec x}\sum_{y}{\rm Tr}\big[D_+^{-1}(x,y)\,D_+^{-1}(x,y)^\dagger\big],
  \label{eq:loop_oneend}
\end{equation}
where $y$ runs over the whole lattice. The loop is a sum of positive terms times $-2\mu_\ell$: it is real and negative on every configuration, as are the stored loops of all four ensembles, and the product $\mu_\ell L_{u+d}$ that enters $\sigma_{\pi N}$ carries an explicit factor $\mu_\ell^2$.

The sum over $y$ in Eq.~(\ref{eq:loop_oneend}) is estimated with noise vectors $\eta_r$ that satisfy $\mathbb{E}[\eta_r(y)\eta_r^\dagger(z)]=\delta_{yz}$: with $\phi_r=D_+^{-1}\eta_r$, one inversion per vector,
\begin{equation}
  L_{u+d}(t)\simeq-\frac{2\mu_\ell}{N_r}\sum_{r=1}^{N_r}\sum_{\vec x}\phi_r^\dagger(x)\,\phi_r(x).
  \label{eq:loop_estimator}
\end{equation}
The noise sits at one end of the propagator only, and the sum over the sink $\vec x$ of every time slice comes for free, so that the loop at all insertion times follows from the same inversions. The noise is diluted in spin and color, which removes the contamination from the off-diagonal spin--color elements exactly, and partitioned with the $N_{\rm Had}$ Hadamard vectors of hierarchical probing~\cite{Stathopoulos:2013aci}, which removes that from pairs of sites closer than the probing distance, where the elements of $D_+^{-1}$ are largest. With $N_r$ noise vectors this amounts to $N_{\rm vect}=12N_rN_{\rm Had}$ inversions per configuration (Table~\ref{tbl:Stats-disc}). A quantitative analysis of the variance of such estimators, for Gaussian noise, is given in Ref.~\cite{Giusti:2019kff}.

\section{Error propagation and minimization of the global fits}
\label{app:globalfit}
The best-fit parameters $\hat{\bm\theta}$ of Eq.~(\ref{eq:chi2}) depend on the normalized data points $y_{j,k}$. To propagate the data fluctuations into the fitted parameters, we expand the condition $\partial\chi^2/\partial\bm\theta=0$ to first order in the data and parameter fluctuations, obtaining
\begin{equation}
  \delta\hat{\bm\theta}=-H^{-1}\,\frac{\partial^2\chi^2}{\partial\bm\theta\,\partial\bm y}\,\delta\bm y,
  \label{eq:errprop}
\end{equation}
where $H$ is the Hessian of $\chi^2$ at the minimum and $\delta\bm y$ includes the full fluctuations of both the ratios and their normalization, including those originating from the other ensembles. Applying the $\Gamma$-method to the resulting parameter fluctuations gives their statistical errors and correlations.

As the energy gap approaches zero, the charge and the amplitudes $A_j$ become degenerate, so we start the minimization at a nonzero gap. This starting value does not enter $\chi^2$, and the results do not depend on it. The number of degrees of freedom is the number of data points minus the number of fit parameters. Together with $\chi^2_{\rm min}$, it determines the values of $\chi^2/{\rm dof}$ and the $p$-values reported in Appendix~\ref{app:windows}. For example, the light isoscalar fit at $\tslow=0.8$~fm and $\tcut=0.16$~fm contains $217$ points and has $205$ degrees of freedom.

\section{Fit windows of the global fits}
\label{app:windows}
\begin{figure*}[!htp]
  \includegraphics[width=\textwidth]{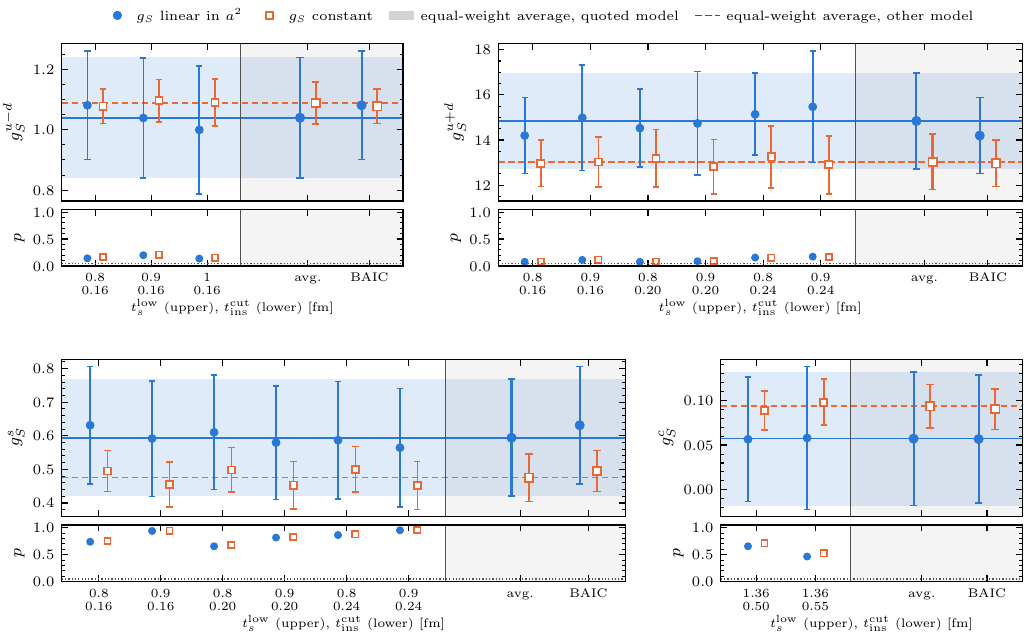}
  \caption{Fit-window variation of the global fits. Upper part of each panel: the continuum charge of every window (labels: $\tslow$ above $\tcut$, in fm) for the model with $\gS{}$ and $\dEthree$ linear in $a^2$ (filled circles) and the constant model (open squares), with the statistical error of the fit. For $\gS{c}$, a plateau, only the charge is linear in $a^2$ or constant. Band and solid line: the equal-weight average of the quoted model  with its statistical and window errors. Dashed line: the equal-weight average of the other model. Right of the separator, for both models: the equal-weight average (avg.) and the average with the BAIC data-subset weights of Appendix~\ref{app:baic} (BAIC). Lower part: $p$-value of every fit (dotted: $0.05$). The $Z_P$ error is not included.}
  \label{fig:windows}
\end{figure*}

Figure~\ref{fig:windows} shows the result of every window of Sec.~\ref{sec:global} for both continuum models, together with the equal-weight average and the average with the BAIC weights of Appendix~\ref{app:baic}, and Fig.~\ref{fig:normality} the distribution of the quoted averages.

We also check whether the symmetric errors adequately describe the fitted charges (Fig.~\ref{fig:normality}). The distributions obtained by averaging over the fit windows are approximately Gaussian. Their central $68\%$ intervals agree closely with the mean plus or minus one standard deviation, supporting the use of symmetric errors.

For individual fits with a free gap, the profile $\chi^2$ is asymmetric because larger charges correlate with smaller, less constrained gaps. At the $68\%$ level, the asymmetry is only about one tenth of the quoted error. The profiles become non-quadratic farther from the minimum. For the charm plateau fit, the dependence on the parameters is linear, and the profile is quadratic.

For the isovector current, the insertion cut is fixed at $\tcut=0.16$~fm. At $\tcut=0.12$~fm the $p$-values of the three windows drop to $0.04$--$0.08$. At $\tcut=0.20$ and $0.24$~fm the gap is no longer resolved: the continuum gap $\dEthree^{u-d}$ of the windows drops to $270$--$600$~MeV, below the $N\pi\eta$ threshold, with errors of about $400$~MeV, and $\gS{u-d}$ increases by up to $16\%$ as it follows the gap.

Tables~\ref{tab:win_isovector}--\ref{tab:win_charm} list every window of the global fits: $\tslow$ and $\tcut$ in fm, $\chi^2/{\rm dof}$ and $p$-value, the continuum charge, the gap in MeV and the slopes $b$ of the charge in fm$^{-2}$ and $b_E$ of the gap in GeV\,fm$^{-2}$ of the terms linear in $a^2$, for the primary model and for the constant model. The separations are $t_s/a=10$--$16$, $12$--$18$, $14$--$22$ and $17$--$26$ on B64, C80, D96 and E112 at $\tslow=0.8$~fm and $12$--$16$, $14$--$18$, $16$--$22$ and $20$--$26$ at $0.9$~fm for the isovector and light isoscalar currents, $12$--$16$, $14$--$18$, $18$--$22$ and $20$--$26$ at $1.0$~fm for the isovector current, and up to $15a$, $18a$, $21a$ and $25a$ for the strange current.

\begin{figure*}[!htp]
  \includegraphics[width=\textwidth]{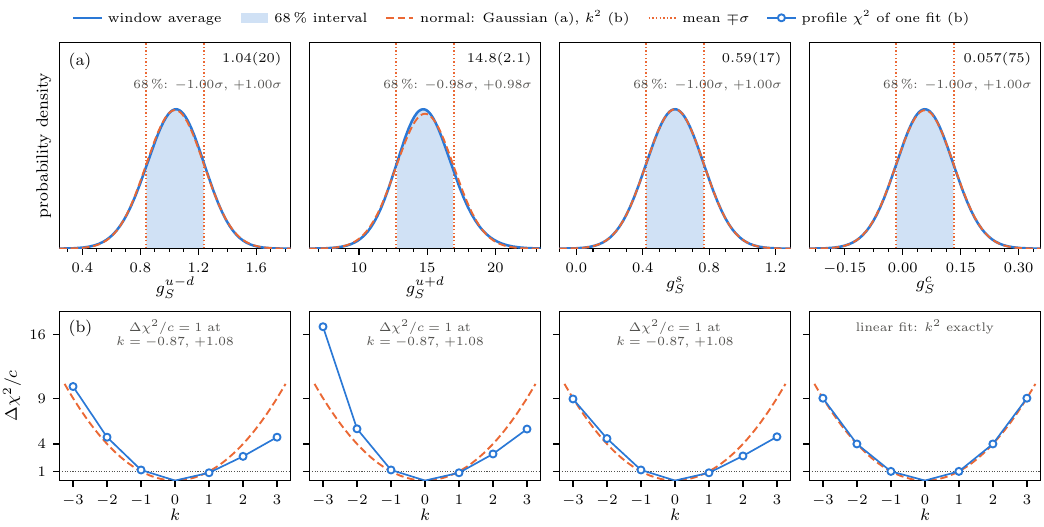}
  \caption{Normality of the quoted results. (a) Distribution of the equal-weight window average, $\frac1R\sum_r\mathcal N(\gS{};g_r,\delta g_r^2)$ (solid, central $68\%$ interval shaded), and the normal distribution with the same mean and width (dashed, mean $\mp\sigma$ dotted). The numbers give the result and the ends of the $68\%$ interval relative to the mean, in units of $\sigma$. The $Z_P$ error is not included. (b) Profile $\chi^2$ of the quoted model at the window of Fig.~\ref{fig:ratios}: $\Delta\chi^2/c$ with the charge shifted by $k$ errors and every other parameter refitted (points, joined by lines), against the normal expectation $k^2$ (dashed), with $c$ the mean of $\Delta\chi^2$ at $k=\pm1$. The numbers give where $\Delta\chi^2/c=1$. For $\gS{c}$ the plateau fit is linear in its parameters and $\Delta\chi^2/c=k^2$ exactly.}
  \label{fig:normality}
\end{figure*}

\begin{table*}[!htp]
\caption{Isovector charge: windows of the global fits to $Z_P^{s}R_{u-d}$.}
\label{tab:win_isovector}
\begin{ruledtabular}
\begin{tabular}{cc cccccc ccc}
 & & \multicolumn{6}{c}{$g_S$, $\dEthree$ linear in $a^2$} & \multicolumn{3}{c}{$g_S$, $\dEthree$ constant} \\
\cline{3-8}\cline{9-11}
$\tslow$ & $\tcut$ & $\chi^2/{\rm dof}$ & $p$ & $\gS{u-d}$ & $\dEthree^{u-d}$ & $b$ & $b_E$ & $\chi^2/{\rm dof}$ & $\gS{u-d}$ & $\dEthree^{u-d}$ \\
\hline
0.8 & 0.16 & 226.6/205 & 0.14 & 1.08(18) & 914(394) & $0(44)$ & 28(88) & 226.8/207 & 1.078(57) & 1026(125) \\
0.9 & 0.16 & 195.6/180 & 0.20 & 1.04(20) & 724(349) & $19(49)$ & 48(82) & 196.9/182 & 1.096(70) & 907(132) \\
1.0 & 0.16 & 177.4/158 & 0.14 & 1.00(21) & 917(342) & $25(51)$ & 12(80) & 178.1/160 & 1.090(78) & 968(128) \\
\end{tabular}
\end{ruledtabular}
\end{table*}

\begin{table*}[!htp]
\caption{Light isoscalar charge: windows of the global fits to $Z_P^{ns}R_{u+d}$.}
\label{tab:win_light}
\begin{ruledtabular}
\begin{tabular}{cc cccccc ccc}
 & & \multicolumn{6}{c}{$g_S$, $\dEthree$ linear in $a^2$} & \multicolumn{3}{c}{$g_S$, $\dEthree$ constant} \\
\cline{3-8}\cline{9-11}
$\tslow$ & $\tcut$ & $\chi^2/{\rm dof}$ & $p$ & $\gS{u+d}$ & $\dEthree^{u+d}$ & $b$ & $b_E$ & $\chi^2/{\rm dof}$ & $\gS{u+d}$ & $\dEthree^{u+d}$ \\
\hline
0.8 & 0.16 & 234.3/205 & 0.08 & 14.2(1.7) & 344(52) & $-311(264)$ & 12.9(9.8) & 235.6/207 & 13.0(1.0) & 395(41) \\
0.9 & 0.16 & 203.1/180 & 0.11 & 15.0(2.3) & 316(84) & $-494(417)$ & 20(19) & 205.0/182 & 13.0(1.1) & 395(43) \\
0.8 & 0.20 & 197.8/171 & 0.08 & 14.5(1.7) & 327(47) & $-351(236)$ & 14.9(9.6) & 199.3/173 & 13.2(1.3) & 384(49) \\
0.9 & 0.20 & 175.8/152 & 0.09 & 14.7(2.3) & 316(87) & $-507(393)$ & 24(22) & 177.6/154 & 12.8(1.2) & 406(52) \\
0.8 & 0.24 & 172.7/155 & 0.16 & 15.1(1.8) & 297(47) & $-452(250)$ & 20(12) & 174.9/157 & 13.3(1.4) & 379(53) \\
0.9 & 0.24 & 153.4/138 & 0.18 & 15.5(2.5) & 280(88) & $-635(414)$ & 31(23) & 155.8/140 & 12.9(1.3) & 399(56) \\
\end{tabular}
\end{ruledtabular}
\end{table*}

\begin{table*}[!htp]
\caption{Strange charge: windows of the global fits to $Z_P^{ns}R_{s}$.}
\label{tab:win_strange}
\begin{ruledtabular}
\begin{tabular}{cc cccccc ccc}
 & & \multicolumn{6}{c}{$g_S$, $\dEthree$ linear in $a^2$} & \multicolumn{3}{c}{$g_S$, $\dEthree$ constant} \\
\cline{3-8}\cline{9-11}
$\tslow$ & $\tcut$ & $\chi^2/{\rm dof}$ & $p$ & $\gS{s}$ & $\dEthree^{s}$ & $b$ & $b_E$ & $\chi^2/{\rm dof}$ & $\gS{s}$ & $\dEthree^{s}$ \\
\hline
0.8 & 0.16 & 184.8/198 & 0.74 & 0.63(17) & 271(150) & $-33(33)$ & 30(35) & 186.0/200 & 0.495(61) & 387(57) \\
0.9 & 0.16 & 139.3/167 & 0.94 & 0.59(17) & 269(173) & $-34(31)$ & 43(41) & 140.6/169 & 0.455(66) & 432(73) \\
0.8 & 0.20 & 159.1/167 & 0.66 & 0.61(17) & 308(159) & $-27(33)$ & 19(38) & 159.9/169 & 0.498(67) & 384(71) \\
0.9 & 0.20 & 126.6/142 & 0.82 & 0.58(17) & 304(185) & $-31(30)$ & 36(47) & 127.6/144 & 0.453(70) & 439(91) \\
0.8 & 0.24 & 131.0/150 & 0.87 & 0.59(17) & 352(181) & $-21(33)$ & 8(39) & 131.8/152 & 0.500(68) & 388(76) \\
0.9 & 0.24 & 102.2/128 & 0.95 & 0.56(18) & 359(214) & $-26(31)$ & 23(48) & 103.1/130 & 0.452(71) & 451(98) \\
\end{tabular}
\end{ruledtabular}
\end{table*}

\begin{table*}[!htp]
\caption{Charm charge: the two windows of the plateau fits to $Z_P^{ns}R_{c}$ for $1.36\le t_s\le1.54$~fm, for the constant model and the model linear in $a^2$ (primary).}
\label{tab:win_charm}
\small
\begin{ruledtabular}
\begin{tabular}{c cc ccc}
 & \multicolumn{2}{c}{constant} & \multicolumn{3}{c}{linear in $a^2$} \\
\cline{2-3}\cline{4-6}
$\tcut$ [fm] & $\chi^2/{\rm dof}$ & $\gS{c}$ & $\chi^2/{\rm dof}$ & $\gS{c}$ & $b$ \\
\hline
0.50 & 9.8/13 & 0.089(22) & 9.5/12 & 0.057(69) & 7(14) \\
0.55 & 11.0/12 & 0.098(26) & 10.7/11 & 0.058(80) & 9(17) \\
\end{tabular}
\end{ruledtabular}
\end{table*}

\section{Single-ensemble fits}
\label{app:single}

\begin{figure*}[p]
  \includegraphics[width=0.80\textwidth]{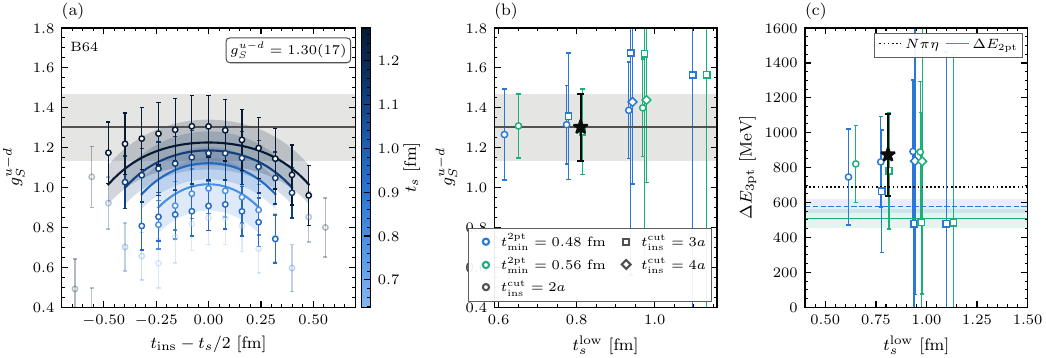}\\
  \includegraphics[width=0.80\textwidth]{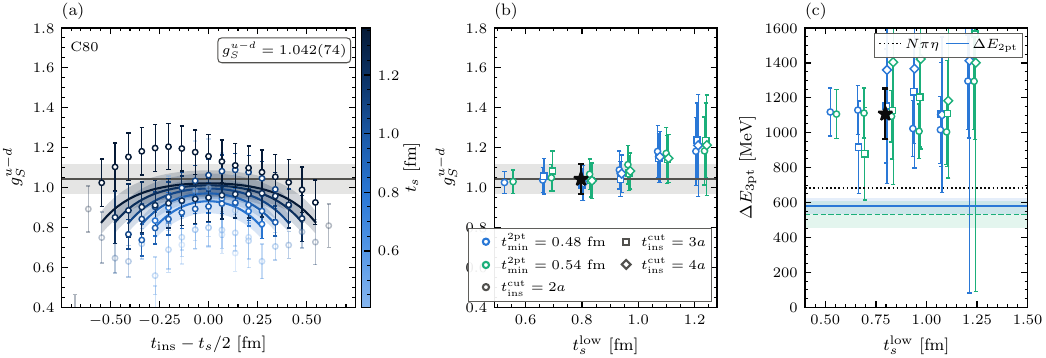}\\
  \includegraphics[width=0.80\textwidth]{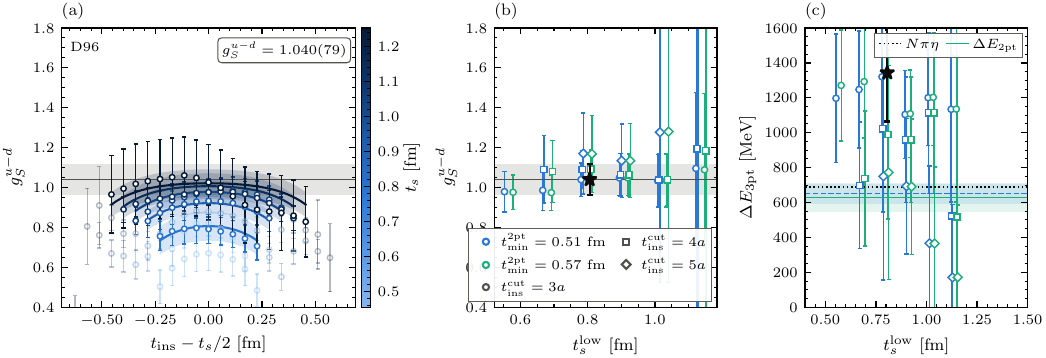}\\
  \includegraphics[width=0.80\textwidth]{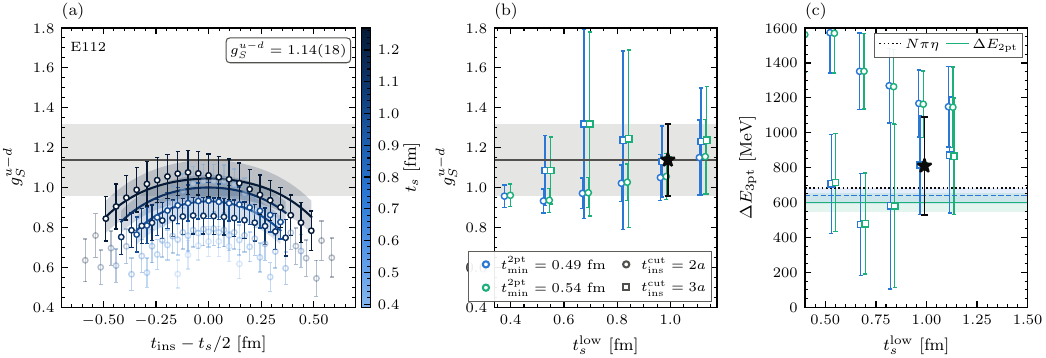}
  \caption{Single-ensemble fits of the isovector ratio on B64, C80, D96 and E112 (top to bottom). (a) Normalized ratio $Z_P^{s}(1+r_1e^{-\dEtwo t_s})R_{u-d}$ against $\tins-t_s/2$ for all separations (color), with the fit and its error band over the fit window (faded points lie outside it) and the resulting charge (gray band and box). (b) The charge against $\tslow$ for the two two-point fit ranges (colors) and the insertion cuts (symbols). The star is the fit shown in (a), at $\tslow=0.80$--$0.83$~fm and the cut closest to $0.16$~fm, the only cut used for this current. For E112 we show the cuts $2a$ and $3a$ only and use $\tslow=0.98$~fm, where the charge and the gap are stable under a change of $\tslow$ and of the cut. At $\tslow=0.83$~fm the cut $3a$ does not resolve the gap, $580(468)$~MeV. The values of Table~\ref{tab:charges} are the averages of this fit and the fit at the next larger $\tslow$. (c) The three-point gap $\dEthree$ against $\tslow$, compared with the two-point gap $\dEtwo$ of the two fit ranges (bands) and with the $N\pi\eta$ threshold $m_\pi+m_\eta$ (dotted). In panel (c) of Figs.~\ref{fig:single_l} and~\ref{fig:single_s}, the dashed lines are the noninteracting $N\pi\pi$ levels in the volume of the ensemble.}
  \label{fig:single_iv}
\end{figure*}

\begin{figure*}[p]
  \includegraphics[width=0.82\textwidth]{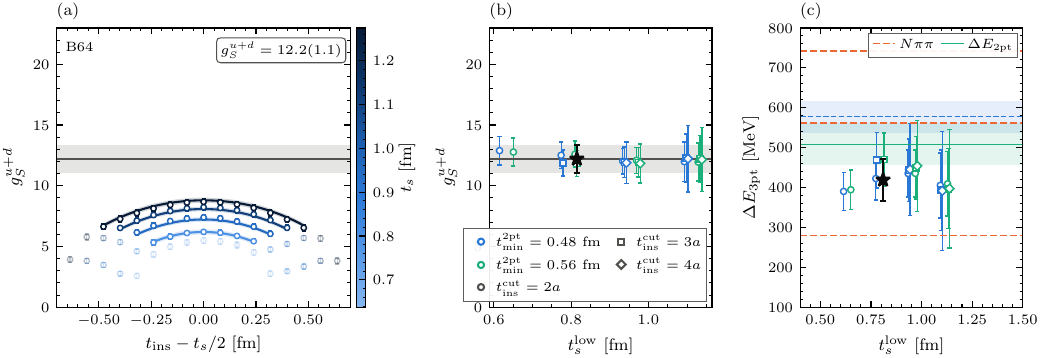}\\
  \includegraphics[width=0.82\textwidth]{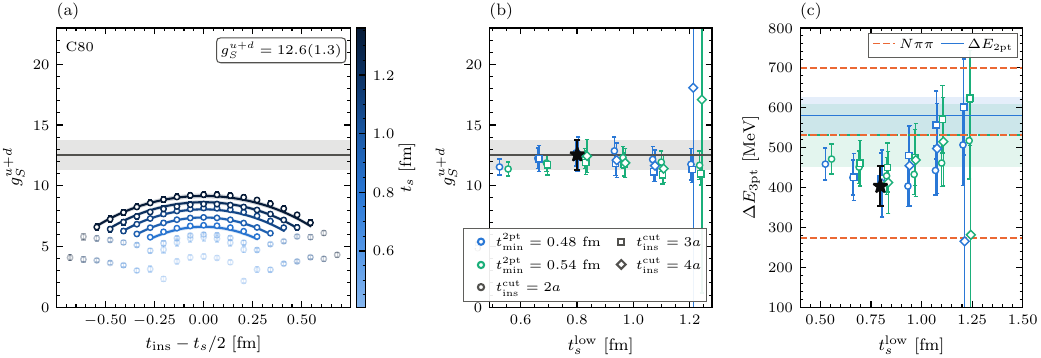}\\
  \includegraphics[width=0.82\textwidth]{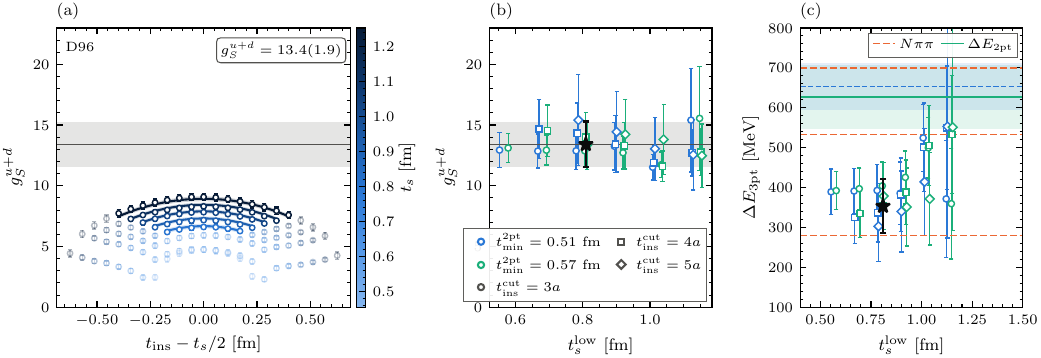}\\
  \includegraphics[width=0.82\textwidth]{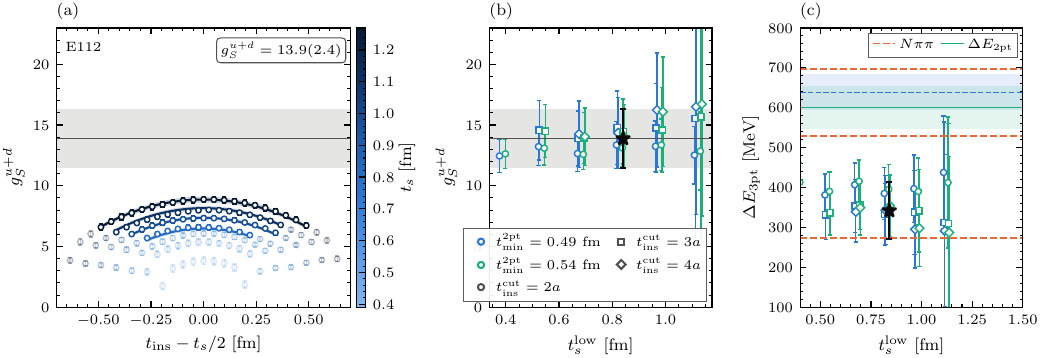}
  \caption{As Fig.~\ref{fig:single_iv}, for the light isoscalar ratio of Eq.~(\ref{eq:ratio_isoscalar}), renormalized with $Z_P^{ns}$. The gray bands, the box and the star in (b) are the mean over the insertion cuts at the quoted $\tslow=0.80$--$0.83$~fm (Appendix~\ref{app:single}). The fit curves in (a) and the star in (c) are the fit at $\tcut=0.14$--$0.23$~fm.}
  \label{fig:single_l}
\end{figure*}

\begin{figure*}[p]
  \includegraphics[width=0.82\textwidth]{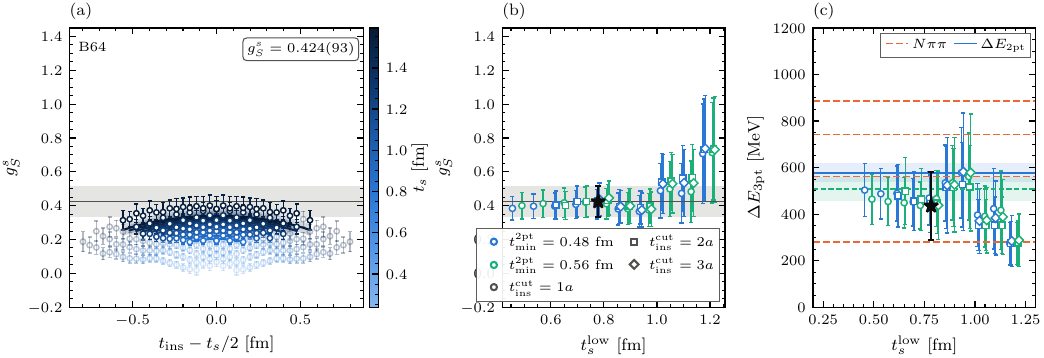}\\
  \includegraphics[width=0.82\textwidth]{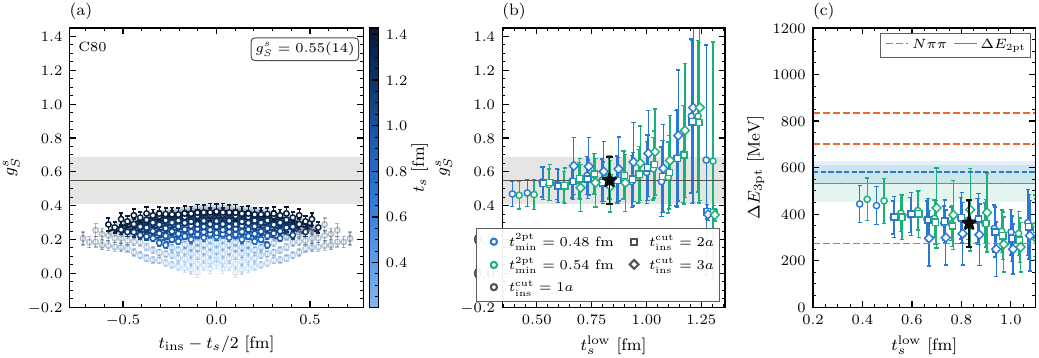}\\
  \includegraphics[width=0.82\textwidth]{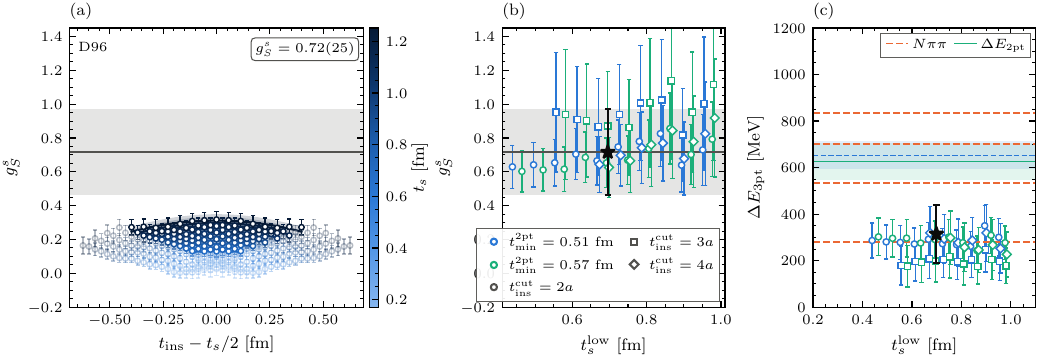}\\
  \includegraphics[width=0.82\textwidth]{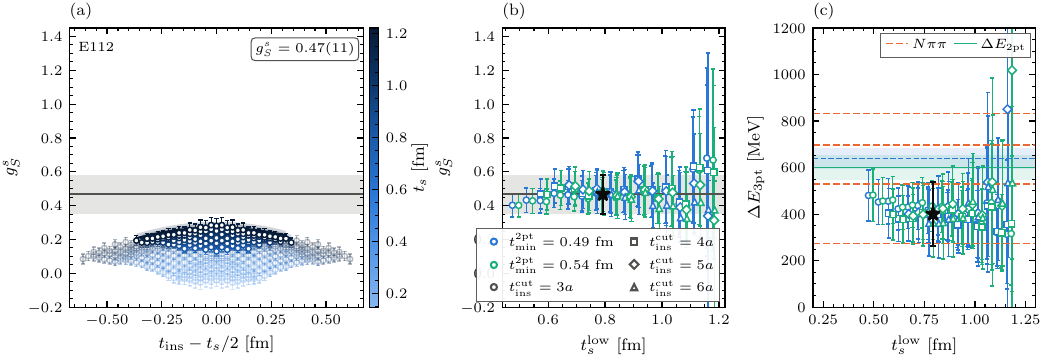}
  \caption{As Fig.~\ref{fig:single_iv}, for the strange ratio, renormalized with $Z_P^{ns}$ and fitted with $B_j=0$. The gray bands, the box and the star in (b) are the mean over the insertion cuts at the quoted $\tslow=0.68$--$0.82$~fm (Appendix~\ref{app:single}). The fit curves in (a) and the star in (c) are the fit at $\tcut=0.14$--$0.24$~fm. The D96 data do not resolve the gap: at the quoted $\tslow$ and $\tcut=4a$, holding it at $311$ or $435$~MeV gives $\gS{s}=0.63$ or $0.51$ with $\chi^2/{\rm dof}=0.92$ or $0.93$, and at $3a$ the fit finds $198(91)$~MeV with $\gS{s}=0.87(32)$, so that the charge of this ensemble follows its fitted gaps, the lowest of the four ensembles. The global fit, with the gap shared, gives $0.50(9)$ at the lattice spacing of D96.}
  \label{fig:single_s}
\end{figure*}

\begin{figure*}[p]
  \includegraphics[width=0.58\textwidth]{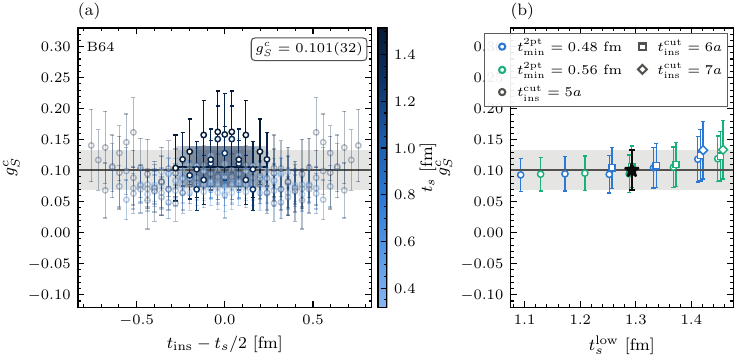}\\
  \includegraphics[width=0.58\textwidth]{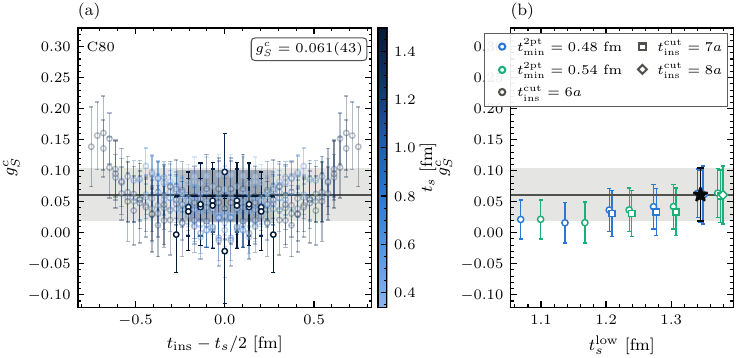}\\
  \includegraphics[width=0.58\textwidth]{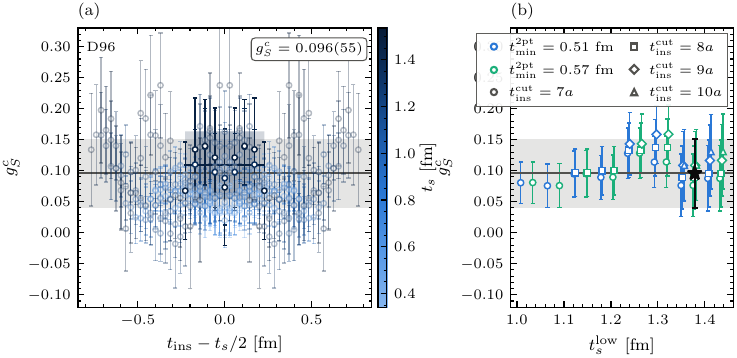}\\
  \includegraphics[width=0.58\textwidth]{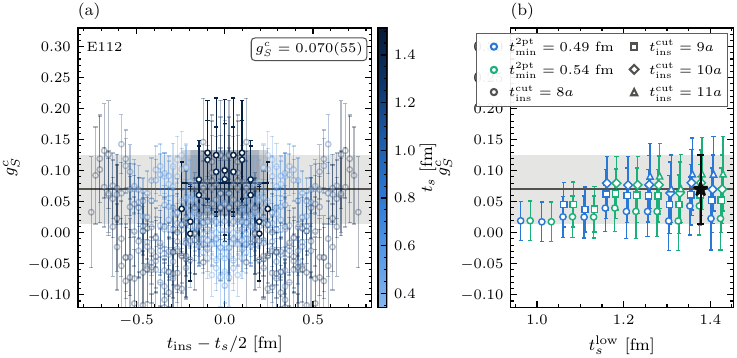}
  \caption{Single-ensemble fits of the charm ratio on B64, C80, D96 and E112 (top to bottom). (a) Normalized ratio $Z_P^{ns}(1+r_1e^{-\dEtwo t_s})R_{c}$ against $\tins-t_s/2$ for all separations (color), with the constant fitted to the averages of the points of each separation over the insertion window (bands over the window), here at $\tcut=0.48$--$0.51$~fm, and the mean over the insertion cuts at the quoted $\tslow$ (gray band and box). (b) The charge against $\tslow$ for the two two-point fit ranges (colors) and insertion cuts between $0.39$ and $0.57$~fm (symbols). The star is the mean over the cuts at the quoted $\tslow=1.27$--$1.37$~fm (Appendix~\ref{app:single}). A constant has no gap, so there is no panel (c).}
  \label{fig:single_c}
\end{figure*}

Figures~\ref{fig:single_iv}--\ref{fig:single_c} show the fits of each ensemble on its own that enter the two-step procedure of Sec.~\ref{sec:twostep}, in units of the renormalized charges: the normalized ratio $(1+r_{1,j}e^{-\dEtwoj t_s})Z_{P,j}R_{q,j}$ and the fitted charge $g_{S,j}^{q}$ of Eq.~(\ref{eq:fit}) contain the $Z_P$ factor of the ensemble, whose error is not included in the figures. Each ensemble uses the two-point input of its own two-state fit, for two starting times $t_{\rm min}$ of the two-point fit, and the fit of Eq.~(\ref{eq:fit}) is repeated for every $\tslow$ and several insertion cuts, with the separations $t_s\ge\tslow$ shown in panel (a). In each row, panel (a) shows the ratio with the fit at the quoted window, and panels (b) and (c) the charge and the gap $\dEthree$ over all fits. The gray bands, the boxed value and the star in panel (b) are the per-ensemble value of the per-ensemble-fit block of Table~\ref{tab:charges}: the mean of the fits at the quoted $\tslow$ and two-point range over the insertion cuts, the points of the color of the star at its $\tslow$, with the root mean square of their errors and their spread added in quadrature. The fit curves in panel (a) and the star in panel (c) belong to the fit at the quoted cut. The isovector current is fitted at a single cut, and its figure shows the fit at the chosen $\tslow$, whereas the value in Table~\ref{tab:charges} is the average with the fit at the next larger $\tslow$.

\section{Information criteria}
\label{app:baic}

For a correlated least-squares fit with $\chi^2$ and $k$ fitted parameters we use ${\rm BAIC}=\chi^2+2k$, the least-squares form of the Akaike information criterion, and weights $w_i\propto e^{-{\rm BAIC}_i/2}$ among fits to the same data~\cite{Jay:2020jkz}. Let $Q_{r,g}$ and $\delta Q_{r,g}$ be the value and the error of a charge from the fit of window $r$ with the model $g$ of the $a^2$ dependence, either both $\gS{}$ and $\dEthree$ linear in $a^2$ or both constant. The two models are fitted to the same data, so that within a window they are weighted with their BAIC weights $v_{g|r}$, normalized to $\sum_gv_{g|r}=1$. This gives the mean $\mu_r=\sum_gv_{g|r}Q_{r,g}$ and the variance $V_r=\sum_gv_{g|r}[\delta Q_{r,g}^2+(Q_{r,g}-\mu_r)^2]$ of window $r$. The $R$ windows contain different data and are combined with equal weights, $\bar Q=\frac1R\sum_r\mu_r$, with the variance $V=\frac1R\sum_rV_r+\frac1R\sum_r(\mu_r-\bar Q)^2$. In the data-subset check below the windows are compared with ${\rm BAIC}=\chi^2+2k+2N_{\rm cut}$, where $N_{\rm cut}$ is the number of data points of the largest window that a window leaves out, the discarded points being described by a saturated model~\cite{Neil:2022joj}. Removing $d$ points is then favored only if $\chi^2$ improves by more than $2d$, which here puts the weight on the largest window.

We use these criteria only to check the equal-weight prescription of Sec.~\ref{sec:global}. As in Sec.~\ref{sec:tests}, the relative statements of the companion letter in units of the sigma terms carry over to the isoscalar charges. (i) Averaging within each window over the gap linear in $a^2$ and constant, with BAIC weights, lowers the light and strange results by $6\%$ and $8\%$, within half an error~\cite{Alexandrou:2026sigma}. (ii) The data-subset weighting of the windows, as in Ref.~\cite{Alexandrou:2024ozj}, puts all the weight on the window with the most data, $\tslow=0.8$~fm and $\tcut=0.16$~fm (for $\gS{c}$, where the fitted points are the averages of the ratio over the insertion window, one per separation and ensemble, $14$ at the cut of $0.50$~fm and $13$ at $0.55$~fm, $84\%$ on the cut of $0.50$~fm). It shifts the primary results by $+0.21$, $-0.30$, $+0.21$ and $-0.01$ standard deviations of the equal-weight average for $\gS{u-d}$, $\gS{u+d}$, $\gS{s}$ and $\gS{c}$, and those of the other continuum model by at most $0.27$ (Fig.~\ref{fig:windows}): the equal-weight and the BAIC averages are equivalent. (iii) Weighting the constant and the linear models over all windows with BAIC gives the constant model a weight of $0.87$, $0.79$, $0.80$ and $0.71$: the information criterion prefers the model with fewer parameters, which is why the choice between the two is made on physical grounds, in advance.

\section*{Acknowledgments}

 We would like to thank all members of the Extended Twisted Mass Collaboration for a very enjoyable cooperation. The authors acknowledge support from the projects IMAGE-N (EXCELLENCE/0524/0459), MuonHVP (EXCELLENCE/0524/0017), StrongILA (EXCELLENCE/0524/0001), PulseQCD (EXCELLENCE/0524/0269), DeNuTra (EXCELLENCE/0524/0455), partonWF (VISION ERC/0525/0010), RobustSigma (EXCELLENCE/0925/0325), and LENA-QCD (POST-DOC/0925 - ROandOther/0180) funded by the European Regional Development Fund and the Republic of Cyprus through the Cyprus Research and Innovation Foundation. C.A. and G.K. also acknowledge partial support from the European Joint Doctorate project AQTIVATE funded by the European Commission under the Marie Sklodowska-Curie Doctoral Networks action and Grant Agreement No 101072344. The authors gratefully acknowledge the Gauss Centre for Supercomputing e.V. (www.gauss-centre.eu) for funding this project by providing computing time through the John von Neumann Institute for Computing (NIC) on the GCS Supercomputers JUWELS, JUWELS Booster~\cite{JUWELS-BOOSTER} and JUPITER Booster at J\"ulich Supercomputing Centre (JSC). We also acknowledge computing time granted on Piz Daint and Alps at Centro Svizzero di Calcolo Scientifico (CSCS) via the projects s849, s982, s1045, s1133 and s1197, and access to the LUMI supercomputer through the Chronos programme under project IDs CH17-CSCS-CYP. The authors also acknowledge the Texas Advanced Computing Center (TACC) at University of Texas at Austin for providing HPC resources.

\bibliography{biblio}

\end{document}